\documentclass[11pt,letterpaper]{article}
\usepackage[T1]{fontenc}
\usepackage{lmodern}
\usepackage[margin=1in]{geometry}
\usepackage{amsmath,amssymb,amsthm,booktabs,graphicx,microtype,needspace}
\usepackage[bookmarksnumbered,hidelinks,pdfauthor={Wei Su and Xueqiao Wang},pdftitle={The Storage Cost of a Delayed Index in Gaussian Sign Detection}]{hyperref}
\newtheorem{theorem}{Theorem}
\newtheorem{lemma}{Lemma}
\newtheorem{proposition}{Proposition}
\newtheorem{corollary}{Corollary}
\newcommand{\PP}{\mathbb P}
\newcommand{\E}{\mathbb E}
\newcommand{\R}{\mathbb R}
\newcommand{\one}{\mathbf 1}
\newcommand{\cW}{\mathcal W}
\newcommand{\bstar}{B^\star}
\newcommand{\sgn}{\operatorname{sgn}}
\newcommand{\ceil}[1]{\left\lceil #1\right\rceil}
\newcommand{\floor}[1]{\left\lfloor #1\right\rfloor}
\newcommand{\pmset}{\{-1,1\}}
\newcommand{\doi}[1]{\href{https://doi.org/#1}{doi:\,#1}}
\newcommand{\rate}{K_\eta}
\newcommand{\la}{\lambda_\eta}
\newcommand{\dd}{\,\mathrm{d}}
\newcommand{\half}{\tfrac{1}{2}}
\newcommand{\ind}[1]{\one_{\{#1\}}}
\renewcommand{\thesection}{\Roman{section}}

\renewcommand{\thetable}{\Roman{table}}
\newenvironment{keywords}{\par\small\noindent\textbf{Keywords.}\enspace}{\par}
\date{}
\title{The Storage Cost of a Delayed Index in Gaussian Sign Detection}
\author{Wei~Su%
\thanks{Wei Su is with the School of Mathematics and Statistics,
Beijing Jiaotong University, Beijing 100044, China
(e-mail: su.wei@bjtu.edu.cn).}\enspace and\enspace Xueqiao~Wang%
\thanks{Xueqiao Wang is with Beijing Union University,
Beijing 100101, China (e-mail: ldxueqiao@buu.edu.cn).}\textsuperscript{,\,}%
\thanks{Corresponding author: Xueqiao Wang.}}
\begin{document}
\maketitle

\begin{abstract}
A recorder observes a signal of amplitude $a$ and unknown sign along one of $n$ known unit directions in standard Gaussian noise. With the active index known, one bit achieves the optimal sign error probability $Q(a)$, the standard normal upper tail. We determine the minimum fixed message length when only the decoder receives the index. For orthogonal directions, error at most $p=Q(a)^\eta$ per index and sign (fixed $1/2<\eta<1$) requires $\max\{K_\eta nQ(t),\log_2\log_2 n\}$ bits to first order as $a,n\to\infty$ at arbitrary relative rates, where $t=a-Q^{-1}(p)$. We derive $K_\eta$ explicitly and locate the regime transition. The first term accounts for preserving signs of projections near magnitude $t$, while the second arises because any two indices must yield opposite decoded signs for some message. As $nQ(t)\to\infty$, these costs add to first order if a discretized optimal accuracy allocation (including exact sign recovery for the largest-magnitude projections) must hold for all index and sign patterns of prescribed group sizes. In each state, however, the true signed projection falls within $O(1/a)$ of $t$ with probability $O(p)$. Reserving exact sign coverage for the retained extreme projections while allowing the remaining requirements to fail near $t$ with conditional probability vanishing uniformly across states adds only $o(p)$ error, so one code attains the larger cost. With bounded Gram operator norm, directions within acute angle $O(1/a)$ can share a sign. In the first term, $n$ is then replaced by an effective count whose logarithm is the R\'enyi capacity of an auxiliary Gaussian channel that also reveals the local group. Averaging errors equally over states replaces this capacity with Sibson mutual information at the uniform input, both of R\'enyi order $1/(1-\sqrt{\eta})$.
\end{abstract}

\section{Introduction}
A seismic station can store the polarity of a wave arrival in one bit if it knows when the wave arrived. When the arrival time is determined only later---by comparing records across multiple stations---how much of its waveform must the station retain so that, once given the arrival time, it can still report whether the ground first moved up or down?

As a canonical model, consider $n$ independent unit-variance Gaussian observations in which one coordinate has mean $+a$ or $-a$ and the remaining $n-1$ have mean zero. After compressing the record into a fixed-length message, the decoder learns the active index and must recover its sign. Retaining the signs of the largest magnitudes is natural, yet explicitly storing their locations can cost far more than storing their signs, even though the decoder will know the one index that matters.

To avoid spending bits on locations, encoder and decoder agree in advance on a fixed public table with $n$ columns and one row of signs per message. If the two largest magnitudes occur at positions $7$ and $19$ with signs $+$ and $-$, the encoder sends the index of any row matching $(+,-)$ in those columns, and the decoder reads the column revealed to it. Because each row serves many subsets of positions, the minimum length is governed by how few rows suffice.

Even when few noise coordinates compete with the signal, the table cannot be arbitrarily small. If columns $7$ and $19$ coincide, their shared entry must separate a positive signal at $7$ from a negative signal at $19$. With $Q$ denoting the standard normal upper tail, the optimal equal-prior test on the full record has error $Q(a/\sqrt{2})$, exceeding $p=Q(a)^\eta$ for large $a$ whenever $\eta>1/2$. All columns must therefore be distinct. Since a $B$-bit message indexes at most $2^B$ rows, giving at most $2^{2^B}$ distinct columns, any feasible code requires at least $\Lambda_n=\log_2\log_2 n$ bits.

To count competing signs, note that a positive signal falls below $t=a-Q^{-1}(p)$ with probability $p$. Under pure noise, on average $H=nQ(t)$ coordinates exceed $t$ and another $H$ fall below $-t$. As $H\to\infty$, storing the signs of the $(2+o(1))H$ largest magnitudes suffices even when every omission counts as an error; arranging fair guesses on omissions shortens the list further (Section~\ref{sec:list}). Because the likelihood ratio varies smoothly across $t$ rather than jumping at a cutoff, letting the prescribed mismatch probability vary continuously with magnitude lowers the sign-representation cost to $K_\eta H$ bits to first order, with $K_\eta$ given in Section~\ref{sec:model}. At $\eta=0.64$, the coefficient of $H$ drops from $2$ (omissions charged as errors) to roughly $1.682$ (fair guesses off the list) and to $1.570$ under continuously varying accuracy.

A central question is whether the sign cost $K_\eta H$ and the column cost $\Lambda_n$ must add. Requiring a single table to satisfy a discretized accuracy allocation for \emph{every} choice of positions and signs---with exact reproduction on at least two positions---forces the subset of rows meeting a weighted error bound on the remaining positions to distinguish all unused columns, making the two costs add to $(K_\eta+o(1))H+\Lambda_n$ bits (Section~\ref{sec:coverage}). Under the detection criterion, however, the code only needs to bound the error in each of the $2n$ signal states. Because the true signed score falls within $O(1/a)$ of $t$ with probability $O(p)$, we can reserve worst-case exact coverage solely for the strongest scores well above $t$---reducing their count to an arbitrarily small fraction $\rho H$---while allowing a vanishing conditional failure probability in the threshold window, adding only $o(p)$ to the risk. One table then achieves $\max\{K_\eta H,\rho H+\Lambda_n\}+o(H)$ bits; letting $\rho\downarrow 0$ yields the orthogonal first-order length $\max\{K_\eta H,\Lambda_n\}$. At $\eta=0.64$ and $H/\Lambda_n\to 1$, this lowers the leading length from roughly $2.570\,\Lambda_n$ to $1.570\,\Lambda_n$ bits.

In waveform measurements such as seismic traces, scores at nearby times share overlapping samples and are correlated. Identical directions need only one sign, whereas directions separated at angles of order $1/a$ exhibit score differences on the same $1/a$ scale that governs sign accuracy. When the Gram matrix has bounded operator norm, grouping nearby directions into bounded-size clusters replaces $n$ in the sign cost by an effective count $N_{\rm eff}$, whose logarithm is the R\'enyi capacity of an auxiliary Gaussian channel revealing the cluster label and a local Gaussian observation. Because correlated scores can have a singular joint law, our converse perturbs the scores slightly, reveals only clusters crossing threshold, and bounds the Kullback--Leibler divergence from the product of cluster marginals by $O(H/a)$ (Lemma~\ref{lem:sparse}), capturing even the information from unrevealed clusters staying below threshold. Averaging errors uniformly over all $2n$ states replaces R\'enyi capacity by Sibson mutual information at the uniform input, which can place the same directions on opposite sides of the regime transition (Section~\ref{sec:average}).

\subsection{Relation to earlier work}
Our public table relates to downlink massive random access, static retrieval, and covering arrays. In coded downlink massive random access \cite{song}, a base station knows the active users and broadcasts a common message from which each user reads its bit; extensions allow expected distortion \cite{lossy} or compress the selected covering-array row according to its distribution \cite{liao}. Here, by contrast, the recorder must infer candidate positions from noisy data and account for omissions within a fixed bit budget. Exact agreement on a list corresponds to static retrieval \cite{pagh} via a binary covering array \cite{lawrence}. Whereas Kang and Yu \cite{kang} obtain a doubly logarithmic cost for assigning a fixed number of users to distinct slots, here a binary test enforces $\log_2\log_2 n$ even when some patterns are missing; partial covering arrays \cite{sarkar} bound only the global missing fraction, which could concentrate on one state near $t$, whereas we secure a uniform statewise bound.

From an information-theoretic perspective, the delayed index both selects the function to compute \cite{orlitsky} and specifies the observation law up to a sign. Unlike rate-limited pattern recognition \cite{westover} or quadratic similarity queries \cite{ingber}, our decoder outputs a single sign at a queried index. Related communication-constrained Gaussian models appear in distributed testing \cite{szabo} and sparse normal means estimation \cite{amiraz}. Viewing table rows as actions also parallels the incompatible-set approach of Park and Lee \cite{park}; here state and action spaces both grow, yet testing a fixed number of states still pins down the exact length in a moderate-amplitude regime (Appendix~\ref{app:fixed}).

For orthogonal directions, changing measure to pure noise produces independent fair signs weighted by their magnitudes. Martinian, Wornell, and Zamir \cite[Sec.~IV-E, (40)--(41)]{mwz} derived the optimal crossover probabilities for encoder-side weighted binary Hamming distortion; in our setting both the weight law and distortion target scale with $a$, and converting the average-distortion bound into a statewise guarantee requires a single table serving every index and sign simultaneously.

\subsection{Organization}
Section~\ref{sec:model} formulates the model, defines the local clusters and effective count, and states Theorem~\ref{thm:exact} and Corollary~\ref{cor:scale}. Sections~\ref{sec:con} and~\ref{sec:list} derive general converse bounds and exact-list bounds (Propositions~\ref{prop:dual} and~\ref{prop:list}). Section~\ref{sec:sharp} develops variable-accuracy allocation, proves the additive barrier for uniform request coverage (Proposition~\ref{prop:coverage}), and achieves the maximum cost for orthogonal directions. Section~\ref{sec:exact} extends both bounds to correlated directions to complete Theorem~\ref{thm:exact}, followed by average risk (Corollary~\ref{cor:average}) and table memory (Corollary~\ref{cor:storage}). Section~\ref{sec:examples} gives finite-length bounds (Proposition~\ref{prop:finite}) and seismic waveform experiments; Section~\ref{sec:conclusion} concludes. Appendices~\ref{app:sparse}--\ref{app:finite} prove Lemma~\ref{lem:sparse} and Propositions~\ref{prop:fixed} and~\ref{prop:finite}.

\section{Model and main result}\label{sec:model}
Let $u_1,\ldots,u_n$ be known unit vectors in $\R^D$ with Gram matrix $G_{ij}=u_i^{\mathsf T}u_j$, and write $[n]=\{1,\ldots,n\}$. In state $(i,s)\in[n]\times\pmset$, we observe $m$ independent samples from $\mathcal N(su_i,\sigma^2 I_D)$. Rescaling the sample mean by $\sqrt m/\sigma$ yields the sufficient statistic $Z\sim\mathcal N(sa u_i,I_D)$ with $a=\sqrt m/\sigma$. Because the residuals are independent of $Z$ and have a state-independent law, an encoder with private randomness can simulate them, so it suffices to encode $Z$. Write $X=(X_1,\ldots,X_n)$ for the scores $X_j=u_j^{\mathsf T}Z$.

Using private randomness,\footnote{For any fixed finite table, a deterministic encoder attains the same statewise risks: since the state laws of $Z$ are atomless, \cite[Th.~4]{dww} gives a measurable partition preserving the probability of every message under all $2n$ laws, though this need not preserve per-record conditional guarantees or efficiency.} the encoder maps $Z$ to a message $M$ taking at most $2^B$ values ($B\in\mathbb Z_{\ge 0}$). Given $M$ and $i$, the decoder outputs a deterministic sign; its outputs across $[n]$ form one row $W=w(M)\in\pmset^n$ of a fixed public table $\cW$ reused across all records. Only $B$ counts toward per-record storage, and the decoder receives no record identifier, candidate list, or shared seed. Working memory is unrestricted, while public table memory is bounded separately in Section~\ref{sec:storage}. Writing $\PP_{i,s}$ and $\E_{i,s}$ for probability and expectation in state $(i,s)$, we seek
\begin{equation}\label{eq:risk}
 \bstar(p)=\min\bigl\{B:\ \exists\text{ a code with }
 \max_{i,s}\PP_{i,s}(W_i\ne s)\le p\bigr\}.
\end{equation}

Let $\varphi$ and $Q$ denote the standard normal density and upper tail. Knowing $i$, storing $\sgn X_i$ achieves minimax error $Q(a)$. To retain a fixed fraction $\eta\in(1/2,1)$ of $-\ln Q(a)$ as $a$ grows, set
\begin{equation}\label{eq:scale}
 p=Q(a)^\eta,\quad z=Q^{-1}(p),\quad t=a-z,\quad H=nQ(t).
\end{equation}
Unless stated otherwise, $\eta\in(1/2,1)$ is fixed. Put $\Lambda_n=\log_2\log_2 n$, $b=\sqrt\eta$, and $d=1-b$, so $z/a\to b$ and $t/a\to d$. The sign-representation constant is
\begin{equation}\label{eq:constant}
 \la=\left(b\int_0^\infty\frac{v^{b-1}}{1+e^v}\dd v\right)^{1/b},
 \qquad \rate=\frac{2\la}{\ln 2}.
\end{equation}
Throughout, $\ln$ is the natural logarithm, lengths are in bits, and $f\gg g$ (or $g\ll f$) means $g=o(f)$.

\subsection{Local geometry and effective number of directions}
Negating $u_j$ merely exchanges states at $j$ and reverses column $j$, so we measure angular separation by the line distance $\Delta_{ij}=\min_{\pm}\|u_i\pm u_j\|=\sqrt{2(1-|G_{ij}|)}$. Orient two nearby vectors so that $r=u_i^{\mathsf T}u_j>0$. Under pure noise ($Z\sim\mathcal N(0,I_D)$), given $X_i=t$, the score $X_j$ has mean $rt$ and variance $1-r^2$. If $\Delta_{ij}=h/a$ for fixed $h$, then $a(X_j-X_i)$ has conditional mean and variance converging to $-dh^2/2$ and $h^2$, so a neighbor can remain in the same $1/a$ window at large $a$; at any fixed positive angle this probability vanishes.

Connect $i$ and $j$ whenever $\Delta_{ij}\le a^{-3/4}$ and let $\mathcal B$ be the resulting connected components. The exponent $3/4\in(1/2,1)$ ensures $a^{-3/4}\gg 1/a$ (capturing all pairs at bounded rescaled distance) while $a\Delta_{ij}^2\to 0$ inside each component; the exact internal distances still determine its contribution. Assume $G\preceq C I_n$ for a fixed $C$. Then $G^2\preceq CG$, so $\sum_j G_{ij}^2\le C$ for every $i$. A connected subtree on $\lfloor C\rfloor+1$ vertices would place all its lines within distance $\lfloor C\rfloor a^{-3/4}$ of the root, yielding $G_{\text{root},j}^2=(1-\Delta_{\text{root},j}^2/2)^2=1-O(a^{-3/2})$ and contradicting $\sum_j G_{\text{root},j}^2\le C$ for large $a$. Each component therefore has at most $\lfloor C\rfloor$ members. Aligning its vectors toward one member produces vectors $v_i$ with pairwise distances $O_C(a^{-3/4})$, unique up to a common sign flip.

These conditional fluctuations match Gaussian log-likelihood ratios. Let $f_i$ be the density of $\mathcal N(da v_i,I_D)$. If $x\sim f_i$ and $\|v_j-v_i\|=h/a$, then $d^{-1}\ln(f_j(x)/f_i(x))$ has exact mean $-dh^2/2$ and variance $h^2$; Section~\ref{sec:exact} shows that these ratios govern the joint fluctuations within a component conditioned at $t\sim da$. For $A\in\mathcal B$ and nonnegative weights $c=(c_i)_{i\in A}$, define
\[
 P_A(c)=\int_{\R^D}\left(\sum_{i\in A}c_i f_i(x)^{1/d}\right)^d\dd x ,
\]
which governs the pure-noise tail of the weighted component score. With $\Delta_A$ the simplex on $A$, define the component contribution and effective direction count by
\[
 g_A=\left(\max_{\theta\in\Delta_A}P_A(\theta)\right)^{1/b},
 \qquad N_{\rm eff}=\sum_{A\in\mathcal B}g_A .
\]
For the Gaussian channel $\mathsf W_A$ with output density $f_i$ on input $i\in A$, its order-$\alpha$ ($\alpha=1/d$) Sibson mutual information in nats is $I_\alpha(\theta,\mathsf W_A)=b^{-1}\ln P_A(\theta)$ and its R\'enyi capacity is $C_\alpha(\mathsf W_A)=\max_{\theta\in\Delta_A} I_\alpha(\theta,\mathsf W_A)=\ln g_A$ \cite{sibson,nak}; Section~\ref{sec:exact} links per-member risk to the R\'enyi center. Computing $P_A(c)$ requires only the span of differences within $A$, and $g_A=1$ for singletons or groups of identical directions.

\Needspace{4\baselineskip}
\begin{theorem}\label{thm:exact}
Let $G\preceq CI_n$ for a fixed $C$, and put $\gamma_a=N_{\rm eff}/n$. As $a,n\to\infty$ at arbitrary relative rates, uniformly over all such families of directions,
\[
 \boxed{\ \bstar(p)=(1+o(1))\max\{K_\eta\gamma_a H,\Lambda_n\}.\ }
\]
More precisely, if $H\to\infty$, then $\bstar(p)=\max\{\rate\gamma_a H,\Lambda_n\}+o(H)$, whereas if $H$ stays bounded, then $\bstar(p)=\Lambda_n+O(1)$.
\end{theorem}

The additive $o(H)$ term sharpens the regime $1\ll H\ll\Lambda_n$, pinning down $\bstar(p)=\Lambda_n+o(H)$ rather than allowing an extra $K_\eta\gamma_a H$ bits. Local geometry enters solely through $K_\eta N_{\rm eff}Q(t)$, whether or not $\gamma_a$ has a limit, while a constant fraction of columns must always remain distinct up to complementation (Section~\ref{sec:con}).

\subsection{Consequences of the storage law}
Testing a point mass gives $g_A\ge 1$, while subadditivity of $x^d$ and H\"older's inequality yield $P_A(\theta)\le\sum_{i\in A}\theta_i^d\le |A|^b$, so $1/\lfloor C\rfloor\le\gamma_a\le 1$. Orthogonal directions achieve $\gamma_a=1$, whereas repeating each orthogonal direction $\lfloor C\rfloor$ times (with at most one smaller group) attains $1/\lfloor C\rfloor$ asymptotically when $D$ is unrestricted; hence the orthogonal answer holds for every fixed $C<2$.

The operator norm alone does not determine the saving: duplicating either one direction or every direction of an orthogonal family gives $\|G\|=2$, yet $\gamma_a\to 1$ in the first case and $\gamma_a=1/2$ in the second. More generally, whenever $a\min_{i\ne j}\Delta_{ij}\to\infty$, the means $da v_i$ in every component separate without bound; since component sizes are bounded, each $f_i$ puts mass $1-o(1)$ on its nearest-mean Voronoi cell, giving $P_A(\theta)\ge (1-o(1))|A|^b$ under uniform weights and $\gamma_a\to 1$. Even correlations approaching $1$ can leave the leading cost unchanged.

\begin{figure}[tb]
\centering
\includegraphics[width=.66\linewidth]{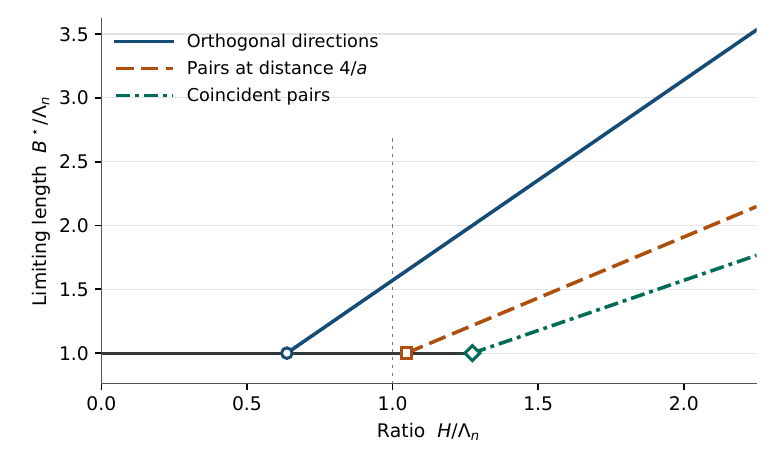}
\caption{Limiting storage cost at $\eta=0.64$ versus $r=\lim H/\Lambda_n$. The curves leave $1$ at $r\simeq 0.637$, $1.047$, and $1.274$ (marked by symbols); the dotted vertical line marks $r=1$.}
\label{fig:transition}
\end{figure}

When $H/\Lambda_n\to r\in(0,\infty)$ and $\gamma_a\to\gamma$, Theorem~\ref{thm:exact} gives $\bstar(p)/\Lambda_n\to\max\{K_\eta\gamma r,1\}$. Consider pairs of directions at distance $h/a$ within each pair, with distinct pairs in orthogonal subspaces. By symmetry and concavity, weights $(1/2,1/2)$ maximize $P_A$, giving per-pair contribution
\[
 g(h)=\left[\E\left(\frac{1+e^{hU-dh^2/2}}{2}\right)^d\right]^{1/b},\qquad U\sim\mathcal N(0,1),
\]
which rises from $g(0)=1$ to $2$ as $h\to\infty$. At $\eta=0.64$, numerical integration gives $g(4)\simeq 1.21635$ (sign cost $\approx 0.95489H$ bits). Along $H/\Lambda_n\to 1$, orthogonal directions require roughly $1.57009\,\Lambda_n$ bits, whereas pairs at distance $4/a$ already need only $(1+o(1))\Lambda_n$ bits; bringing members closer yields no further first-order saving (Fig.~\ref{fig:transition}).

\subsection{Bounds independent of local geometry}
Treating positions individually yields simpler intermediate bounds: Section~\ref{sec:con} proves the lower bounds
\begin{equation}\label{eq:lo}
 \bstar(p)\ge\max\{(\rate/C-o(1))H,\ \Lambda_n-O(1)\},
\end{equation}
while exact list coding (Section~\ref{sec:list}) and variable-accuracy coding for $H\to\infty$ (Section~\ref{sec:sharp}) give
\begin{align}
 \bstar(p)&\le O(1+H)+\Lambda_n,\label{eq:up}\\
 \bstar(p)&\le(\rate+o(1))H+\Lambda_n.\label{eq:upsharp}
\end{align}
Section~\ref{sec:transition} replaces the sum in \eqref{eq:upsharp} by the maximum for $G=I_n$, and Section~\ref{sec:exact} incorporates local sign sharing to obtain $\gamma_a$.

\subsection{Regime transitions in terms of amplitude}
Locating the transitions in Fig.~\ref{fig:transition} in terms of $a$ requires the polynomial factor in the Gaussian tail.

\begin{corollary}\label{cor:scale}
Under the hypotheses of Theorem~\ref{thm:exact}, put $\kappa=1+d(1-\eta)/b$. Then
\begin{equation}\label{eq:scale2}
 H\sim \frac{b^{-d/b}}{d(2\pi)^{\kappa/2}}\,n a^{-\kappa}e^{-d^2a^2/2},
\end{equation}
and for every fixed $h>0$, with $z_h=Q^{-1}(hp)$,
\begin{equation}\label{eq:scale-shift}
 \frac{Q(a-z_h)}{Q(t)}\to h^{-d/b}.
\end{equation}
For $a^2=2c\ln n+O(1)$ and fixed $c>0$, $\bstar(p)$ has order $n^{1-cd^2}(\ln n)^{-\kappa/2}$ if $c<d^{-2}$ and equals $\Lambda_n+O(1)$ if $c\ge d^{-2}$. For fixed $x\in\R$, if $\tfrac12 d^2 a^2=\ln n-\tfrac12\kappa\ln\ln n-\ln\Lambda_n+x+o(1)$, then $H/\Lambda_n\to C_\eta e^{-x}$ with $C_\eta=d^{\kappa-1}b^{-d/b}(4\pi)^{-\kappa/2}$.
\end{corollary}
\begin{proof}
Expanding $\ln Q(y)=-y^2/2-\ln y-\ln(2\pi)/2+O(y^{-2})$ at $Q(z_h)=h Q(a)^\eta$ gives $z_h/a\to b$. Substituting $\ln z_h=\ln a+\ln b+o(1)$ yields
\[
 z_h^2=\eta a^2-2(1-\eta)\ln a-(1-\eta)\ln(2\pi)-2\ln(bh)+o(1).
\]
Taking square roots gives $a-z_h=t+b^{-1}a^{-1}\ln h+o(a^{-1})$ relative to $h=1$, and applying the tail expansion to $Q(a-z_h)$ proves \eqref{eq:scale2} (at $h=1$) and \eqref{eq:scale-shift}. The fixed-$c$ estimates follow from \eqref{eq:lo} and \eqref{eq:up}; in the critical regime, $a\sim\sqrt{2\ln n}/d$ substituted into \eqref{eq:scale2} gives the stated limit.
\end{proof}

When $\gamma_a\to\gamma$, the two costs match at $x=\ln(K_\eta\gamma C_\eta)$ (at $\eta=0.64$, $x\simeq -1.017$ for orthogonal directions and $x\simeq -1.710$ for coincident pairs); setting $c=d^{-2}$ in the coarser scaling misses both transitions since $H\to 0$ there.

\emph{Endpoints of the accuracy range.} At $\eta=1$, the equal-prior test at each $i$ is unique a.e., so mutual absolute continuity forces reproduction of all $n$ signs simultaneously, requiring $n$ bits for linearly independent directions. For $0<\eta\le 1/2$ and orthogonal directions, storing only the sign of the largest absolute score gives error at most $Q(a)+(n-1)Q(a/\sqrt2)\le p$ for large $a$ along $n=\floor{a^{1/4}}$, so the $\Lambda_n$ lower bound in \eqref{eq:lo} cannot hold uniformly for $\eta\le 1/2$.

\section{Two restrictions on the decoder table}\label{sec:con}
An arbitrary code may select a table row by any rule, without ever forming a candidate list. To lower-bound the number of signs that a feasible table must represent, we analyze its behavior under pure noise, where every observation record can occur under all $2n$ signal states and the likelihood ratio at each coordinate prices the cost of a mismatch.

\subsection{The cost of a single mismatch}
Let $\PP_0$ denote the distribution of the experiment when $Z\sim\mathcal N(0,I_D)$ under the same encoder (including its private randomness), and write $\E_0$ for expectation under $\PP_0$, so that $X\sim\mathcal N(0,G)$. At a fixed index $i$, the likelihood ratios of states $(i,+1)$ and $(i,-1)$ relative to $\PP_0$ are $e^{\pm aX_i-a^2/2}$. Whenever a row $w$ agrees with $\sgn X_i$, the error at index $i$ is charged to the smaller likelihood ratio $e^{-a|X_i|-a^2/2}$, whereas a mismatch charges it to the larger one $e^{a|X_i|-a^2/2}$. To separate these two contributions, define
\begin{align}
 A_0&=e^{at-a^2/2},\qquad
 V(x)=e^{a(|x|-t)}(1-e^{-2a|x|}),\notag\\
 D_a&=2(p-Q(a))/A_0,\qquad
 F(v)=\ln 2-\ln(1+e^{-v}),\label{eq:defs}
\end{align}
and let $E_i(w)=\ind{w_i\ne\sgn X_i}$. Since the smaller likelihood ratio integrates to $2Q(a)$ and the difference between the two likelihood ratios equals $A_0 V(X_i)$, averaging over the two signs at a single index $i$ gives
\[
 \frac{1}{2}\sum_{s\in\pmset}\PP_{i,s}(W_i\ne s)
 = Q(a)+\frac{A_0}{2}\E_0[V(X_i)E_i(W)].
\]
Every feasible code under \eqref{eq:risk} therefore satisfies $\E_0[V(X_i)E_i(W)]\le D_a$ for each $i\in[n]$, a coordinatewise constraint that will be essential in Section~\ref{sec:exact} when nearby directions carry unequal weights. Averaging over $i\in[n]$ yields the global identity
\begin{equation}\label{eq:tilt}
 \frac{1}{2n}\sum_{i,s}\PP_{i,s}(W_i\ne s)
 = Q(a)+\frac{A_0}{2n}\E_0\sum_i V(X_i) E_i(W).
\end{equation}
Notice that even at a single index, this identity controls only the average error over the two signs, whereas our achievability proofs must bound the two signs separately.

Under pure noise, conditional on $|X_i|$, the sign $\sgn X_i$ is equally likely to agree or disagree with any fixed row $w$. The conditional expectation of $\exp(-vE_i(w))$ is therefore $(1+e^{-v})/2=e^{-F(v)}$, which allows us to compare the encoder's chosen row $W$ against all rows in $\cW$.

\begin{proposition}\label{prop:dual}
If $G\preceq CI_n$, then for $U\sim\mathcal N(0,1)$ and any $\lambda\ge0$,
\begin{equation}\label{eq:dual}
 \bstar(p)\ge\frac{n}{C\ln 2}
 \big[\E F(\lambda V(U))-\lambda D_a\big].
\end{equation}
\end{proposition}
\begin{proof}
For standard jointly Gaussian coordinates whose covariance matrix is bounded above by $CI_n$, the Gaussian product inequality \cite[Th.~1(i)]{chen} gives
\begin{equation}\label{eq:cdp}
 \E_0\prod_j \psi_j(X_j)\le\prod_j\bigl(\E_0 \psi_j(X_j)^C\bigr)^{1/C}
\end{equation}
for all nonnegative measurable functions $\psi_j$. For each fixed row $w\in\cW$, define
\[
 S_w=\sum_i \big[F(\lambda V(X_i))-\lambda V(X_i)E_i(w)\big].
\]
By the conditional normalization above, each exponentiated summand has mean one under $\PP_0$, so \eqref{eq:cdp} implies $\E_0 e^{S_w/C}\le 1$. Pointwise, $e^{S_W/C}\le\sum_{w\in\cW}e^{S_w/C}$; taking expectations and applying Jensen's inequality yields $\E_0 S_W\le C B\ln 2$. Since \eqref{eq:tilt} bounds the expected weighted mismatch sum by $nD_a$ for any feasible code, substituting this bound into $\E_0 S_W$ proves \eqref{eq:dual}.
\end{proof}

At $|U|=t$, the weight $V(U)$ is close to one, and increasing $|U|$ by $1/a$ multiplies it by approximately $e$. This motivates rescaling relative to $t$ via $y=a(|U|-t)$, whose density divided by $Q(t)$ is
\begin{equation}\label{eq:dens}
 \frac{2\varphi(t)}{aQ(t)}\exp\left(-\frac{t}{a}y-\frac{y^2}{2a^2}\right)
 \ind{y\ge-at}.
\end{equation}
For each fixed $y\in\R$, this normalized density converges to $2d e^{-dy}$ while $V(t+y/a)\to e^y$. Because $0\le F(v)\le\min\{v/2,\ln 2\}$ for $v\ge 0$ and $V(t+y/a)\le e^y$, both tails are dominated by integrable exponentials. Moreover, since $at-a^2/2=(t^2-z^2)/2$, we have $A_0=\varphi(z)/\varphi(t)$, and Mills' ratio gives
\begin{align}
 \frac{\E F(\lambda V(U))}{Q(t)}
 &\longrightarrow 2d\int_0^\infty F(\lambda v)v^{-1-d}\dd v,\notag\\
 \frac{D_a}{Q(t)}&\longrightarrow 2d/b .\label{eq:limit}
\end{align}
Integrating the first limit by parts using $F'(u)=1/(1+e^u)$ reduces it to $2\lambda^d I_b$, where $I_b=\int_0^\infty u^{b-1}/(1+e^u)\dd u$. The function $\lambda\mapsto 2\lambda^d I_b-2d\lambda/b$ is maximized at $\lambda=(bI_b)^{1/b}=\la$ with maximum value $2\la$, which establishes the first lower bound in \eqref{eq:lo}.

\subsection{Separation of decoder columns}
The dual bound \eqref{eq:dual} becomes small when few noise coordinates reach $t$. Even in that regime, distinguishing pairs of indices remains necessary on atypical records. To extend the two-column argument of the Introduction to correlated directions, fix $0<\rho<2\eta-1$ (so that $(1+\rho)/2<\eta$). Since $G^2\preceq CG$ implies $\sum_j G_{ij}^2\le C$, connecting indices $i$ and $j$ whenever $|G_{ij}|>\rho$ produces a graph of maximum degree at most $C/\rho^2$; a greedy independent set therefore contains at least $n/(1+C/\rho^2)$ indices.

If two columns in this independent set coincide, their shared output separates state $(i,+1)$ from state $(j,-1)$ with error at most $p$ under each state; complementary columns yield the same separation between $(i,+1)$ and $(j,+1)$. In either case, the two signal means are separated by Euclidean distance at most $a\sqrt{2+2\rho}$, so the optimal equal-prior test on the entire observation vector has error probability at least $Q(a\sqrt{(1+\rho)/2})$, which strictly exceeds $p=Q(a)^\eta$ for all sufficiently large $a$. The columns indexed by the independent set must therefore be distinct up to complementation. Since a table with $2^B$ rows admits at most $2^{2^B-1}$ columns up to complementation, we obtain the second lower bound in \eqref{eq:lo}. In the orthogonal case $G=I_n$, all $n$ columns must be distinct up to complementation whenever $Q(a/\sqrt2)>p$.

Appendix~\ref{app:fixed} generalizes this incompatibility test to prescribed patterns on $k$ columns and determines the exact storage length in a regime where a fixed-size list suffices. We next compare \eqref{eq:lo} with the storage cost of reproducing all signs on a candidate list.

\section{Exact agreement on a list}\label{sec:list}
For $1\le L\le n$, suppose the encoder retains the signs of the $L$ observations with the largest magnitudes, and let $\mathcal L_L$ denote their indices (breaking ties by index). We first bound the table size needed to reproduce every sign pattern on every $L$-subset of columns, and then choose $L$ so that the active index is rarely omitted.

A binary covering array of strength $L$ realizes every sign pattern on every choice of $L$ columns. Drawing $K$ independent rows of independent fair signs leaves a fixed pattern on $L$ columns uncovered with probability at most $\exp(-K 2^{-L})$. Since there are at most $(2n)^L$ choices of $L$ columns and their signs, a union bound yields a fixed table of length
\begin{equation}\label{eq:array}
 B\le \min\bigl\{n,\ L+\ceil{\log_2(L\ln(2n)+1)}\bigr\}.
\end{equation}
Given an observation, the encoder transmits the index of a matching row. An error can occur only if the signed score $Y=sX_i$ is negative or if $i\notin\mathcal L_L$. Evaluating the omission probability solely at the threshold $Y=t$ would be far too loose: at $Y=t$ the probability of seeing $L$ competitors can greatly exceed $p$, whereas $Y$ rarely falls so close to $t$. We therefore retain the explicit dependence on $Y$ and integrate over its Gaussian law.

\subsection{A conditional tail bound}
In state $(i,s)$, we have $Y\sim\mathcal N(a,1)$, and conditional on $Y=y$, each competing score $X_j$ ($j\ne i$) with correlation $r=G_{ij}$ has distribution $\mathcal N(sry,1-r^2)$. Because $\sum_j G_{ij}^2\le C$, we reserve $r_0=\ceil{4C}$ slots in the list for all indices with $|r|>1/2$. Among the remaining competitors, let $N_y$ count those satisfying $|X_j|\ge y$, and write $\mu(y)=\E_{i,s}[N_y\mid Y=y]$.

We claim that for a constant $D_C$ depending only on $C$, all sufficiently large $T$, and every $x\ge 0$,
\begin{equation}\label{eq:decay}
 \mu(T+x)\le M_0 e^{-\zeta T x},\quad
 M_0=D_C(1+nQ(T)),\quad \zeta=1/3.
\end{equation}
To verify \eqref{eq:decay}, note that each retained competitor contributes at most $2Q\bigl(y\sqrt{(1-|r|)/(1+|r|)}\bigr)$. At $y=T$, competitors with $|r|\le T^{-2}$ alter the Gaussian tail by at most a constant factor, while the at most $CT^4$ competitors with $T^{-2}<|r|\le 1/2$ each contribute at most $2Q(T/\sqrt3)$, for a combined expectation of at most $2CT^4 Q(T/\sqrt3)=o(1)$ that is absorbed into the additive constant $1$ in $M_0$. For the decay in $x$, each one-sided tail has the form $Q(cy)$ with $c=(1\pm r)/\sqrt{1-r^2}\ge 1/\sqrt3$ (so $c^2\ge 1/3$). Applying $Q(v)/Q(u)\le e^{-(v^2-u^2)/2}$ for $v=c(T+x)\ge u=cT\ge 0$ gives $Q(c(T+x))/Q(cT)\le e^{-c^2(2Tx+x^2)/2}\le e^{-Tx/3}$, proving \eqref{eq:decay}.

Conditioning on $Y$ subtracts a positive semidefinite matrix from the covariance of the remaining competitors, whose conditional variances are all at least $3/4$; after standardization, their covariance matrix is bounded above by $C'I$ with $C'=4C/3$. Applying the Gaussian product inequality \eqref{eq:cdp} to the exponentiated count indicators yields, for every real $\theta$,
\begin{equation}\label{eq:mgf}
 \ln\E_{i,s}[e^{\theta N_y}\mid Y=y]\le\mu(y)(e^{C'\theta}-1)/C'.
\end{equation}
For any integer $\ell>M_0$, applying Chernoff's bound at $y=T+x$ gives
\begin{multline*}
 \PP_{i,s}(N_{T+x}\ge\ell\mid Y=T+x)\\
 \le \exp\!\big(-[J(\ell,M_0)+(\ell-M_0)\zeta Tx]/C'\big),
\end{multline*}
where $J(\ell,v)=\ell\ln(\ell/v)-\ell+v$, using the elementary bound $J(\ell,v e^{-u})\ge J(\ell,v)+(\ell-v)u$ for $u\ge 0$. Writing $z'=a-T$ and using $\varphi(x-z')\le\varphi(z')e^{z' x}$ to integrate over $x\ge 0$, we obtain for $L=\min(n,\ell+r_0)$ that
\begin{equation}\label{eq:miss}
 \PP_{i,s}(Y\ge T,\ i\notin\mathcal L_L)
 \le\frac{\varphi(z')e^{-J(\ell,M_0)/C'}}{(\ell-M_0)\zeta T/C'-z'}
\end{equation}
whenever the denominator is positive. In the orthogonal case $G=I_n$, we may take $r_0=0$, $\zeta=C'=1$, and $M_0=2(n-1)Q(T)$.

\subsection{A sufficient list length}
Set $z'=Q^{-1}(p/2)$ and $T=a-z'$, so that $\PP_{i,s}(Y<T)=p/2$. Choosing
\[
 \ell=\ceil{M_0+\frac{C'}{\zeta T}
 \left(z'+\frac{\varphi(z')}{Q(z')}\right)}
\]
makes the denominator in \eqref{eq:miss} at least $\varphi(z')/Q(z')$; since $J(\ell,M_0)\ge 0$ implies $e^{-J(\ell,M_0)/C'}\le 1$, the right-hand side of \eqref{eq:miss} is at most $Q(z')=p/2$, ensuring total error at most $p$. By Corollary~\ref{cor:scale} (with $h=1/2$) and the boundedness of $z'/T$ and $\varphi(z')/(T Q(z'))$, we have $nQ(T)=O(H)$ and hence $L=O(1+H)$. Substituting into \eqref{eq:array} establishes \eqref{eq:up}.

\subsection{Error probability on omission}
For orthogonal directions, the shortest feasible list depends on how omissions are treated. A conservative requirement that guarantees error at most $p$ regardless of the decoder outputs off the list is
\begin{equation}\label{eq:listcrit}
 \max_{i,s}\PP_{i,s}\{Y\le 0\text{ or }i\notin\mathcal L_L\}\le p ,
\end{equation}
which charges every omission as an error. To determine the sharpest achievable risk under list coding, consider any encoder that observes all magnitudes and only the signs on $\mathcal L_L$, and is required to reproduce every listed sign exactly. Writing $O=\{i\notin\mathcal L_L\}$, let $R_L$ denote the minimum worst-state error probability in this class with no restriction on message length.

\begin{proposition}\label{prop:list}
For $G=I_n$ and $1\le L<n$,
\[
 R_L=\PP_{i,s}(Y<0,O^c)+\tfrac12\PP_{i,s}(O),
\]
and this risk is attainable within the bit bound \eqref{eq:array}. As $H\to\infty$, the smallest list lengths satisfying \eqref{eq:listcrit} and $R_L\le p$ are, respectively,
\[
 (2+o(1))H\quad\text{and}\quad
 (c_\eta+o(1))H,\qquad c_\eta=2^{1-d/b}.
\]
\end{proposition}
\begin{proof}
Fix an index $i$. On the omission event $O$, the observations available to the encoder have the exact same subprobability distribution under both signal signs at $i$, so the two state error probabilities restricted to $O$ sum to $\PP_{i,s}(O)$. On the event $O^c$, the prescribed listed sign is wrong precisely when $Y<0$. Averaging over $s\in\pmset$ yields the lower bound on $R_L$.

To attain equality within \eqref{eq:array}, we construct a table closed under row negation by drawing $2^{B-1}$ independent fair rows together with their negatives (the full $2^n$-row table is also closed under negation). Each complementary pair covers a prescribed $L$-pattern with probability $2^{1-L}$, so the union bound of \eqref{eq:array} yields the same bit bound. Given an observation, the encoder multiplies the $L$ listed signs by the sign of the largest absolute score, selects the first row matching this normalized pattern, and restores the leading sign by choosing either that row or its negative. On the event $O$, conditional on all magnitudes, the listed signs are independent fair bits; hence the leading sign is fair and independent of the normalized pattern, making the output at index $i$ fair under either signal sign.

For $y\ge 0$, write $F_L(y)=\PP\{\operatorname{Bin}(n-1,2Q(y))\ge L\}$ for the conditional probability of $O$ given $|Y|=y$. Pairing the contributions of $Y=y$ and $Y=-y$ gives the finite-sample identity
\[
 R_L=Q(a)+\frac12\int_0^\infty
 [\varphi(y-a)-\varphi(y+a)]F_L(y)\dd y ,
\]
which shows in particular that $R_L$ is nonincreasing in $L$.

Now suppose $H\to\infty$ with $L/H\to c>0$. Setting $T_u=t+u/a$ for any fixed $u\in\R$, standard normal tail ratios give
\begin{equation}\label{eq:ratio}
 \frac{Q(T_u)}{Q(t)}\to e^{-du},\qquad
 \frac{\PP_{i,s}(Y<T_u)}{p}\to e^{bu}.
\end{equation}
Let $u_c=d^{-1}\ln(2/c)$, so that at $Y=T_{u_c}$ the conditional expected number of competitors is asymptotic to $cH$. For any fixed $\epsilon>0$, the conditional mean exceeds $L$ by a positive multiple of $H$ at $T_{u_c-\epsilon}$, so binomial concentration and monotonicity imply $F_L(y)=1-o(1)$ uniformly for $0\le y\le T_{u_c-\epsilon}$. Conversely, at $T=T_{u_c+\epsilon}$, the gap $L-2(n-1)Q(T)$ is a positive multiple of $H$; since $\varphi(a-T)=O_{c,\epsilon}(ap)$ and the denominator in \eqref{eq:miss} has order $Ha$, \eqref{eq:miss} bounds $\PP_{i,s}(Y\ge T,\,O)$ by $o(p)$. Because $\PP_{i,s}(Y<0)=Q(a)=o(p)$, evaluating \eqref{eq:ratio} at $u_c\pm\epsilon$ and letting $\epsilon\downarrow 0$ yields
\[
 \frac{\PP_{i,s}(O)}{p}\to(2/c)^{b/d},\qquad
 \frac{R_L}{p}\to\tfrac12(2/c)^{b/d}.
\]
Since the risk in \eqref{eq:listcrit} differs from $\PP_{i,s}(O)$ by at most $Q(a)$, monotonicity yields both asymptotic list lengths.
\end{proof}

Because every sign pattern on a prescribed list occurs with positive probability for orthogonal scores, reproducing all listed signs requires at least $L$ bits. When $H\gg\Lambda_n$, the overhead in \eqref{eq:array} is $o(H)$, so the list lengths of Proposition~\ref{prop:list} are also the leading bit costs. We next relax exact reproduction on the list itself.

\section{Variable-accuracy sign representation}\label{sec:sharp}
List coding treats the threshold abruptly, demanding exact reproduction just above the cutoff and discarding the sign immediately below it, whereas the mismatch penalty in \eqref{eq:tilt} varies smoothly with the magnitude. In this section we assume $H\to\infty$, determine the optimal mismatch probability as a function of the rescaled magnitude $y_j=a(|X_j|-t)$, and then construct a single fixed table attaining the resulting storage length under \eqref{eq:risk}.

\subsection{The limiting allocation}\label{sec:alloc}
For a candidate mismatch profile $q(y)\in[0,1/2]$, let $h(q)=-q\ln q-(1-q)\ln(1-q)$ be the binary entropy in nats (with $0\ln 0=0$), and consider the two functionals
\begin{align}
 \mathcal D(q)&=b\int_{\R} e^{by}q(y)\dd y,\label{eq:D}\\
 \mathcal I(q)&=2d\int_{\R} e^{-dy}[\ln 2-h(q(y))]\dd y.\label{eq:I}
\end{align}
The weight in \eqref{eq:D} arises from the signed score $Y=sX_i$ at the active index: the density of $a(Y-t)$ divided by $p$ satisfies
\begin{equation}\label{eq:true}
 \frac{\varphi(t+y/a-a)}{ap}
 =\frac{\varphi(z)}{ap}\exp\left(\frac{zy}{a}-\frac{y^2}{2a^2}\right)
 \ \longrightarrow\ b e^{by}
\end{equation}
uniformly on compact intervals. Meanwhile, \eqref{eq:I} aggregates the storage cost over all competing coordinates: $2de^{-dy}$ is the limiting pure-noise density from \eqref{eq:dens}, and $\ln 2-h(q)$ is the rate in nats required to reproduce a fair bit with crossover probability $q$. We therefore minimize $\mathcal I(q)$ subject to $\mathcal D(q)\le 1$.

Because $b+d=1$, the ratio of the two densities is proportional to $e^y$, recovering the converse weight. For $\lambda>0$, set $q_\lambda(y)=(1+e^{\lambda e^y})^{-1}$. As in the weighted binary calculation of \cite[(41)]{mwz}, $q_\lambda(y)$ is the unique pointwise minimizer of $\ln 2-h(q)+\lambda e^y q$, achieving minimum value $F(\lambda e^y)$. A change of variables yields
\[
 \mathcal D(q_\lambda)=b\lambda^{-b}I_b,\qquad
 \mathcal I(q_\lambda)=2b\lambda^d I_b,
\]
so that $\mathcal D(q_{\la})=1$ and $\mathcal I(q_{\la})=2\la$. Integrating the pointwise inequality at $\lambda=\la$ gives $\mathcal I(q)+(2d\la/b)\mathcal D(q)\ge 2\la+2d\la/b$ for every profile $q$, confirming that $q_{\la}$ minimizes $\mathcal I(q)$ over all profiles with $\mathcal D(q)\le 1$.

By contrast, the fixed list achieving the second length in Proposition~\ref{prop:list} corresponds (up to its value at the cutoff $u_{c_\eta}=(\ln 2)/b$) to the step profile
\[
 q_{\rm list}(y)=\half\ind{y<(\ln 2)/b},
\]
since omissions yield fair guesses. Direct substitution gives $\mathcal D(q_{\rm list})=1$ and $\mathcal I(q_{\rm list})=c_\eta\ln 2$. Because the pointwise minimizer $q_{\la}$ is unique and differs from $q_{\rm list}$ on a set of positive measure, we have $K_\eta<c_\eta$; at $\eta=0.64$, continuously varying the accuracy saves roughly $6.64\%$ of the leading list cost when $H\gg\Lambda_n$.

\subsection{One table for all requests}
A code achieving small average distortion could still fail consistently on a single coordinate. To ensure a uniform guarantee across all indices, we partition the rescaled scores into intervals and prescribe target signs on selected columns within each interval. Such a collection of disjoint column sets and prescribed signs is called a \emph{request}. Because the table must be fixed prior to observation, the encoder responds to a given request by randomizing over a suitable subset of rows, using the same distribution regardless of which column the decoder will query.

\begin{lemma}\label{lem:cover}
Fix $k$, constants $m_j>0$, $q_j\in[0,1/2]$ for $1\le j\le k$, and $\epsilon>0$. A request consists of disjoint column sets $S_j$ of sizes $l_j\le m_j H$ together with a prescribed sign $\sigma_l$ for each $l\in\bigcup_{j=1}^k S_j$. There exists a single fixed table such that for every request $\mathcal A$, the encoder can sample a row $W$ from a distribution depending only on $\mathcal A$ satisfying
\[
 \PP_{\rm enc}(W_l\ne \sigma_l\mid\mathcal A)
 \le q_j+\epsilon\qquad(l\in S_j),
\]
with zero mismatch probability whenever $q_j=0$. The row index uses at most
\begin{equation}\label{eq:cost}
 \frac{H}{\ln 2}\sum_{j=1}^k m_j[\ln 2-h(q_j)]
 +\log_2\log_2 n+O(\log(H+2))
\end{equation}
bits as $H,n\to\infty$.
\end{lemma}

\begin{proof}
Generate independent rows of independent fair signs. For a fixed request $\mathcal A$, call a row acceptable if it makes exactly $r_j=\floor{q_j l_j}$ mismatches on each set $S_j$. Its acceptance probability is
\[
 P_{\mathcal A}=\prod_{j:l_j>0}2^{-l_j}\binom{l_j}{r_j}.
\]
For any integers $l\ge 1$ and $0\le r\le l$, comparing the mode of the $\operatorname{Bin}(l,r/l)$ distribution against the total mass gives $\binom{l}{r}\ge e^{l h(r/l)}/(l+1)$. Rounding $q_j l_j$ down to $r_j$ changes $l_j h(q_j)$ by at most $O(\ln(l_j+2))$, because for $l\ge 2$ and $0\le q\le 1/2$ the change is bounded by $l h(1/l)$. Setting $S=\sum_{j=1}^k m_j[\ln 2-h(q_j)]$, we obtain $P_{\mathcal A}\ge e^{-HS}(H+2)^{-c}$ uniformly over all requests for a constant $c$ depending on $k$ and $(m_j)$.

Draw $\ceil{e^{HS}(H+2)^{c+3}\ln(2n)}$ independent rows. For any fixed request, the expected number of acceptable row indices is at least $M_1=(H+2)^3\ln(2n)$, and a Chernoff bound shows that fewer than $M_1/2$ rows are accepted with probability at most $e^{-M_1/8}$. Conditional on the set of acceptable row indices, the accepted rows are independent and each has uniformly distributed error subsets of sizes $r_j$ within $S_j$. For any fixed $l\in S_j$, their mismatch indicators at column $l$ are therefore independent Bernoulli random variables with mean $r_j/l_j\le q_j$. On the event that at least $M_1/2$ rows are accepted, Hoeffding's inequality bounds the conditional probability that the empirical mismatch fraction at column $l$ exceeds $q_j+\epsilon$ by $e^{-\epsilon^2 M_1}$.

Since each request involves at most $O(H)$ columns, specifying every column together with its interval label, sign, and a column to test yields at most $\exp[O(H\ln(2n))]$ combinations. A union bound therefore secures a single table in which every nonempty request has acceptable rows and meets every columnwise mismatch bound (the empty request accepts all rows). Given a request, the encoder uses private randomness to choose uniformly among the acceptable row indices (counting repetitions), guaranteeing the bound for every requested column before any averaging over observations. Taking the base-$2$ logarithm of the number of rows gives \eqref{eq:cost}.
\end{proof}

\subsection{Conditional counts in score intervals}
Write $N(J)=\#\{l:y_l\in J\}$ and $\nu(J)=2d\int_J e^{-dv}\dd v$. In state $(i,s)$ we condition on the signed score $Y=sX_i$, with all conditional laws determined by Gaussian regression.

\begin{lemma}\label{lem:counts}
Let $J=[u,v)$ with fixed $u\in\R$ and $v\in(u,\infty]$. For $w=t+y/a$ with $y$ in a fixed compact interval,
\begin{align}
 \E_{i,s}[N(J)\mid Y=w]&=(\nu(J)+o(1))H,\notag\\
 \PP_{i,s}\{N(J)>(\nu(J)+\tau)H\mid Y=w\}
 &\le e^{-c_J H}\label{eq:cp}
\end{align}
for any fixed $\tau>0$, some constant $c_J>0$, and all sufficiently large $a,H$. Both estimates hold uniformly in $y$, the state $(i,s)$, and all $G\preceq C I_n$.
\end{lemma}

\begin{proof}
Put $r_l=G_{il}$. Since $\sum_l r_l^2\le C$, the active index $i$ together with all indices $l\ne i$ satisfying $|r_l|>1/2$ contribute at most $1+\ceil{4C}$ to $N(J)$. Conditional on $Y=w$, each remaining score $X_l$ is Gaussian with mean $s r_l w$ and variance $1-r_l^2$. For $a^{-3}<|r_l|\le 1/2$, the threshold $t+u/a$ exceeds $|r_l w|$ by at least $t/3$ for large $a$; because there are at most $Ca^6$ such indices, their combined expected contribution is at most $2Ca^6 Q(t/3)=o(1)$.

For indices with $|r_l|\le a^{-3}$, the conditional mean is $O(a^{-2})$ and the conditional variance is $1+O(a^{-6})$, so at any fixed endpoint $u$ the two standardized thresholds differ from $t+u/a$ by $O(a^{-2})$. Since the logarithmic derivative of $Q$ near $t$ is $O(a)$, the relative perturbation to each tail probability is $o(1)$. Furthermore, $H\to\infty$ and the exponential decay of $Q(t)$ in $a^2$ ensure $a^6=o(n)$. Applying \eqref{eq:ratio} yields the asserted expectation for $[u,\infty)$, and subtracting two half-lines covers finite intervals.

For the upper-tail bound, let $N'$ count the indices $l\ne i$ with $|r_l|\le 1/2$ falling in $J$. Because conditioning subtracts a positive semidefinite matrix from $G$ and all retained variances are at least $3/4$, the standardized conditional covariance is bounded above by $C'I$ with $C'=4C/3$. Applying \eqref{eq:cdp} to the interval indicators as in \eqref{eq:mgf} gives
\[
 \ln\E_{i,s}[e^{\theta N'}\mid Y=w]
 \le \E_{i,s}[N'\mid Y=w]\,(e^{C'\theta}-1)/C'.
\]
For sufficiently large $a$ and $H$, the mean on the right is at most $(\nu(J)+\tau/3)H$, while overflow of $N(J)$ forces $N'>(\nu(J)+2\tau/3)H$. Choosing a fixed sufficiently small $\theta>0$ in the exponential Markov inequality establishes \eqref{eq:cp}.
\end{proof}

\subsection{Meeting the error requirement at every position}\label{sec:allbins}
Given any rate allowance $\xi>0$ in nats per unit of $H$, choose $\lambda>\la$ close enough to $\la$ that $\mathcal I(q_\lambda)<2\la+\xi/4$, which leaves strict distortion slack $\mathcal D(q_\lambda)<1$. Partition $[-R,R)$ into finitely many half-open intervals $J_j$ and adjoin $J_+=[R,\infty)$. Define $q_j=\sup_{y\in J_j}q_\lambda(y)$ for each finite bin, $q_+=0$, and $m_j=\nu(J_j)+\tau$ for all bins. We choose $R$ large, the partition mesh fine, and then $\epsilon,\tau>0$ small so that
\begin{align}
 e^{-bR}+\sum_{j\ne+}(q_j+\epsilon)b\int_{J_j}e^{by}\dd y&<1,\label{eq:slack}\\
 \sum_{j}m_j[\ln 2-h(q_j)]&<2\la+\xi/2.\label{eq:rateapprox}
\end{align}
Such choices exist because charging all scores below $-R$ as errors contributes $e^{-bR}$ to \eqref{eq:slack}, exact coverage on $[R,\infty)$ contributes $2e^{-dR}\ln 2$ before padding to \eqref{eq:rateapprox}---both vanishing as $R\to\infty$---and the finite-bin sums converge by continuity on $[-R,R]$. All auxiliary parameters are now fixed independently of $n$, $a$, and the signal state.

For each bin $J_j$, set $L_j=\floor{m_j H}$. Among all indices with $y_l\in J_j$, the encoder retains the $L_j$ largest in magnitude $|X_l|$ (or all of them if fewer than $L_j$ occur, breaking ties by index), ignores all indices with $y_l<-R$, and applies Lemma~\ref{lem:cover} to these disjoint sets. By \eqref{eq:cost} and \eqref{eq:rateapprox}, the resulting message length is at most $(2\la+\xi)H/\ln 2+\log_2\log_2 n$ for all sufficiently large $H$ and $n$. Because the encoding rule depends only on the observed scores, we may evaluate its error probability in an arbitrary fixed state $(i,s)$.

Set $T_\pm=t\pm R/a$. Charging the entire low-score event $\{Y<T_-\}$ as an error contributes $(e^{-bR}+o(1))p$ by \eqref{eq:ratio}. On the middle range $\{T_-\le Y<T_+\}$, we have $Y>0$ for large $a$, so $\sgn X_i=s$ and $y_i=a(Y-t)$. On the event $\{y_i\in J_j\}$, the true index $i$ is included in the request unless bin $J_j$ overflows; whenever it is requested, Lemma~\ref{lem:cover} bounds the conditional error probability given the entire record by $q_j+\epsilon$. Taking conditional expectations at $Y=t+y/a$ with $y\in J_j$ and applying Lemma~\ref{lem:counts} gives
\[
 \PP_{i,s}(W_i\ne s\mid Y=t+y/a)
 \le q_j+\epsilon+e^{-c_{J_j}H},
\]
and integrating against \eqref{eq:true} bounds the middle-range contribution divided by $p$ by the sum in \eqref{eq:slack} plus $o(1)$.

Finally, on the high-score event $\{Y\ge T_+\}$, any requested true column is reproduced without error, so a mistake can occur only if $i$ is omitted from the $L=\floor{m_+ H}$ strongest absolute scores overall. An interval-overflow bound at a single point does not suffice here; instead we invoke the integral tail estimate \eqref{eq:miss}. Letting $\mu(w)$ be the conditional competitor mean from Section~\ref{sec:list}, Lemma~\ref{lem:counts} gives $\mu(T_+)\le (\nu(J_+)+\tau/3)H=:M_+$ for large $a,H$. Each competitor included in $\mu(w)$ contributes two Gaussian tails $Q(c_\pm w)$ with $c_\pm=(1\pm r_l)/\sqrt{1-r_l^2}\ge 1/\sqrt3$ (so $c_\pm^2\ge 1/3$), giving $\mu(T_++x)\le M_+e^{-T_+x/3}$ for $x\ge 0$. Applying the derivation of \eqref{eq:miss} with this sharper mean bound and $\ell=L-\ceil{4C}$, we eventually have $\ell-M_+\ge\tau H/2$, denominator of order $Ha$, $J(\ell,M_+)\ge cH$ for some $c>0$, and $\varphi(a-T_+)=O_R(ap)$. The high-score contribution is therefore $O_R(p e^{-cH/C'}/H)=o(p)$ uniformly in $(i,s)$.

Denoting the left-hand side of \eqref{eq:slack} by $A_R$, combining the three uniform estimates yields
\[
 \max_{i,s}\frac{\PP_{i,s}(W_i\ne s)}{p}\le A_R+o(1)<1
\]
for all sufficiently large $a$ and $H$. Letting $\xi\downarrow 0$ proves \eqref{eq:upsharp}. While this settles the orthogonal case whenever $H\gg\Lambda_n$, the additive $\Lambda_n$ term in \eqref{eq:cost} affects the leading order when $H$ and $\Lambda_n$ are comparable.

\subsection{The cost of meeting every request}\label{sec:coverage}
Lemma~\ref{lem:cover} requires a feasible row distribution for every request simultaneously. As the next proposition shows, demanding exact reproduction on as few as two arbitrary positions already forces the sign-representation and column-separation costs to add.

\begin{proposition}\label{prop:coverage}
Suppose a request specifies signs at $L\ge 2$ exact positions and in $k$ additional groups of $\ell_j$ positions each, where the $T=L+\sum_{j=1}^k \ell_j\le n$ positions are distinct and otherwise arbitrary. If a fixed table admits, for every request, a distribution over its rows that matches the exact signs almost surely and has mismatch probability at most $r_j\in[0,1/2]$ at every position in group $j$, then with $h_2=h/\ln 2$ its message length satisfies
\[
 \begin{split}
 B\ \ge\ & L-2+\sum_{j=1}^k\ell_j[1-h_2(r_j)]\\
 &+\log_2\bigl(1+\log_2(n-T+2)\bigr).
 \end{split}
\]
For fixed $k$ and $T=o(n)$, the minimum attainable length exceeds this lower bound by at most $O_k(\log(T+2))$ bits.
\end{proposition}
\begin{proof}
Absorb any group with $r_j=0$ into the exact set. Fix the positions and signs of all remaining groups together with all but two of the exact positions, and retain every row of the table that matches those $L-2$ exact entries and whose mismatch counts $d_j$ in the groups satisfy
\[
 \sum_j w_j d_j\le\sum_j w_j\ell_j r_j,\qquad
 w_j=\ln\frac{1-r_j}{r_j}.
\]
Now pick any two of the $n-T+2$ unused positions and assign any pair of signs to them. Under the row distribution guaranteed for the resulting full request, the expected weighted mismatch $\sum_j w_j d_j$ is at most $\sum_j w_j\ell_j r_j$, so at least one retained row must realize the two assigned signs. Restricted to the retained rows, the $n-T+2$ unused columns must therefore be distinct up to complementation, which forces at least $1+\log_2(n-T+2)$ rows to remain.

Next, keep the initially fixed positions deterministic and draw their prescribed signs independently and uniformly. A given row matches the $L-2$ exact signs with probability $2^{-(L-2)}$, and independently passes the weighted mismatch test with probability at most
\[
 \prod_j\bigl[e^{w_j r_j}(1+e^{-w_j})/2\bigr]^{\ell_j}
 =2^{-\sum_j\ell_j[1-h_2(r_j)]}
\]
by the exponential Markov inequality. Summing this probability over at most $2^B$ rows and comparing with the lower bound on the number of retained rows yields the converse.

For the upper bound, repeat the random-table construction of Lemma~\ref{lem:cover}, accepting a row if it makes zero errors on the exact part and exactly $\max(0,\floor{r_j\ell_j}-1)$ mismatches in group $j$. Whenever this prescribed mismatch count is positive, the mean mismatch fraction within group $j$ lies below $r_j$ by at least $1/T$; whenever it is zero, every accepted row agrees across the entire group. By the same binomial estimate as in Lemma~\ref{lem:cover}, rounding shifts the log acceptance probability by at most $O_k(\log(T+2))$. Choosing the number of rows so that the expected number of accepted rows per request is at least $C_k(T+2)^5\ln(2n)$ for a sufficiently large constant $C_k$ allows a union bound over all $\exp[O_k(T\ln(2n))]$ choices of a request and a column, giving
\[
 B\le L+\sum_{j=1}^k\ell_j[1-h_2(r_j)]+\Lambda_n+O_k(\log(T+2)).
\]
When $T=o(n)$, the final logarithm in the lower bound equals $\Lambda_n+o(1)$, matching the upper bound up to $O_k(\log(T+2))$ bits.
\end{proof}

Specializing Proposition~\ref{prop:coverage} to exact list coding ($k=0$), where every list and sign pattern occurs with positive probability for orthogonal scores, combines with \eqref{eq:array} and Proposition~\ref{prop:list} to give $2H+\Lambda_n+o(H)$ bits under \eqref{eq:listcrit} and $c_\eta H+\Lambda_n+o(H)$ bits when unlisted signs are discarded under the actual error constraint, for every regime with $H\to\infty$.

Similarly, for the discretized allocation in \eqref{eq:slack}--\eqref{eq:rateapprox}, take the full bin capacities as group sizes (padding shorter requests with arbitrary signs) and set $r_j=\min(q_j+\epsilon,1/2)$ on the finite bins (tolerances above $1/2$ carry weight zero in the lower bound and are trivially achieved by $1/2$ in the upper bound). Because $T=O(H)=o(n)$ and the exact-bin capacity diverges, subtracting $\Lambda_n$ and dividing by $H$ yields a limiting per-unit cost of
\[
 m_++\sum_{j\ne+}m_j[1-h_2(r_j)],
\]
which converges to $K_\eta$ by \eqref{eq:I} as the partition is refined and the slack vanishes. The additive $\Lambda_n$ penalty is therefore unavoidable if the allocation must hold for every request; avoiding it requires exploiting the probabilistic structure of the risk criterion \eqref{eq:risk}.

\subsection{Using the same rows for both requirements}\label{sec:transition}
Consider an orthogonal family at $\eta=0.64$ with $H/\Lambda_n\to 1$. Measured in units of $\Lambda_n$, the two fixed-list rules cost approximately $3$ and $2.682$, while meeting every request in the limiting allocation costs approximately $2.570$. To reach $1.570$ under the statewise error criterion \eqref{eq:risk}, recall that the true signed score falls in the middle range with probability only $O_R(p)$. Consequently, if a single table fails on a vanishing conditional fraction of middle-range records in each state, the resulting extra error is $o(p)$, allowing us to reserve worst-case covering exclusively for the signs in the highest interval.

We refer to the signs retained in the highest interval $J_+=[R,\infty)$ as the \emph{exact part} of a request, and to all retained signs (including those in the finite intervals $J_j$) as the \emph{full request}. Call a full request \emph{good} if there exist acceptable row indices (as defined in the proof of Lemma~\ref{lem:cover}) such that uniform sampling among them satisfies the prescribed mismatch bound at every requested column. On a good request, the encoder samples uniformly from these acceptable rows; on any bad request, it simply outputs the index of a row matching the exact part alone. In either case, the decoder reads a single entry from the same public table.

It suffices to treat the regime $H\le a$: whenever $H>a$, the relation $\ln n=\ln H+O(a^2)$ implies $\Lambda_n=o(H)$, so the table constructed in Section~\ref{sec:allbins} already attains the desired bound. Let $S$ denote the left-hand side of \eqref{eq:rateapprox} and $L=\floor{m_+ H}$ the capacity of the exact interval. Generate $N$ independent rows of independent fair signs and adjoin the negative of each row, choosing for a sufficiently large fixed integer $k$ the smallest $N$ satisfying
\[
 N\ge (H+2)^k e^{HS},\qquad
 N\ge (H+2)^k 2^L\ln(2n).
\]
For any fixed full request, the first inequality yields at least $(H+2)^4$ acceptable rows in expectation within the original $N$ rows, and likewise within their $N$ negatives. Applying the count and Hoeffding mismatch estimates of Lemma~\ref{lem:cover} separately to each half shows that each half satisfies the required mismatch fractions with probability at least $1-\tfrac12 e^{-H^2}$ for large $H$. Whenever both halves meet every columnwise bound, their union automatically meets every bound as well (without requiring independence between the two halves), so any fixed full request is bad with probability at most $e^{-H^2}$. Meanwhile, by the covering argument of Section~\ref{sec:list}, the second inequality ensures that every exact part of size at most $L$ is covered with probability $1-o(1)$.

It remains to show that a single realization of the table makes bad requests rare in every state conditional on the true score lying near $t$. Write
\[
 \mathcal M=\{|a(Y-t)|\le R\},\qquad q_t=Q(t),
\]
and for a given table let $F_{i,s}$ be the conditional probability of a bad request given $\mathcal M$ in state $(i,s)$. Because the scores determine the request independently of the random table, $\E_{\rm table}F_{i,s}\le e^{-H^2}$.

Modifying column $i$ of the table could affect almost every request under $\mathcal M$, which is where closure under row negation enters. Fix column $i$ of the original $N$ rows to an arbitrary vector $v\in\pmset^N$. Mapping $v$ to any other vector $v'\in\pmset^N$ by multiplying row $r$ and its negative by $v_r v'_r$ merely swaps selected row pairs, leaving the goodness of every request unchanged while pushing the conditional table law given $v$ onto that given $v'$. The conditional expectation of $F_{i,s}$ given column $i$ is therefore identical for every $v$, and hence still at most $e^{-H^2}$.

For orthogonal directions, every other coordinate $X_j$ ($j\ne i$) is independent of $Y$ and can be included in the request under $\mathcal M$ with probability at most $2Q(t-R/a)\le Kq_t$ for a constant $K$. Altering column $j$ (along with its negative entries) can therefore change $F_{i,s}$ by at most $Kq_t$. Conditional on column $i$, the remaining $n-1$ columns are independent, and the sum of their squared bounded differences is at most $n K^2 q_t^2=K^2 H^2/n$. Applying McDiarmid's bounded differences inequality conditional on column $i$ and then taking expectation over column $i$ gives
\[
 \PP_{\rm table}\{F_{i,s}>e^{-H^2}+1/H\}
 \le \exp\!\bigl\{-2n/(K^2 H^4)\bigr\}.
\]
Because $H\le a$ and $n=H/Q(t)$ grows at least exponentially in $a^2$, this tail is $o(1/n)$. A union bound over all $2n$ states therefore yields a single fixed table that covers every exact part and satisfies $\max_{i,s}F_{i,s}=o(1)$. Since low scores were already charged in full and the exact-interval guarantee is unchanged, only bad requests on $\mathcal M$ can increase the error bound from Section~\ref{sec:allbins}:
\[
 \frac{\PP_{i,s}(W_i\ne s)}{p}
 \le A_R+o(1)+\frac{\PP_{i,s}(\mathcal M)}{p}\,F_{i,s}.
\]
By \eqref{eq:ratio}, $\PP_{i,s}(\mathcal M)/p=O_R(1)$, so the additional term is $O_R(1)\max_{i,s}F_{i,s}=o(1)$ uniformly across all states, and the margin $A_R<1$ in \eqref{eq:slack} yields \eqref{eq:risk}.

Indexing the $2N$ rows requires at most
\[
 \max\{HS/\ln 2,\ L+\Lambda_n\}+O(\log(H+2))
\]
bits. By choosing $R$ sufficiently large and $\tau$ sufficiently small in the partition above so that $L/H\le 2e^{-dR}+\tau<\xi/(4\ln 2)$, \eqref{eq:rateapprox} gives an upper bound of $\max\{K_\eta H,\Lambda_n\}+\xi H/\ln 2+o(H)$. Letting $\xi\downarrow 0$ and combining with \eqref{eq:lo} at $C=1$ completes the proof of Theorem~\ref{thm:exact} for orthogonal directions. Notice that the bound $2Q(t-R/a)$ relied on independence of the scores, whereas concentration relied only on independence of the \emph{table columns}; extending this argument to correlated directions therefore reduces to controlling the conditional request probabilities.

\section{Sharing a sign among nearby directions}\label{sec:exact}
After sign alignment, coincident directions produce identical scores and require only a single column in the table. For distinct but nearby directions, a large score still predicts both signs with high probability, yet their magnitudes can differ appreciably on the $1/a$ scale. To determine how accurately their shared sign must be stored, we weight the coordinatewise error constraint from Section~\ref{sec:con} by nonnegative weights $c_i$. Writing $y_i=a(|X_i|-t)$, in the region where $V(X_i)\approx e^{y_i}$ a shared mismatch across all members of a component $A\in\mathcal B$ having the same observed sign incurs a total weighted penalty close to
\[
 U_A(c)=\sum_{j\in A}c_j e^{y_j}.
\]
Under pure noise, the upper tail of $U_A(c)$ determines how many component signs compete for storage; under signal state $(i,s)$, the neighboring terms inside $A$ help protect the sign at $i$. Conditioning on a single score handles both regimes simultaneously.

Throughout this section we adopt the aligned orientations $v_i$ of Section~\ref{sec:model} (relabeling $G$, $X_i$, and $s$ accordingly) and write $q_t=Q(t)$. Because \eqref{eq:lo} and \eqref{eq:up} settle bounded $H$, passing to subsequences allows us to assume $H\to\infty$; all estimates hold uniformly over allowed direction families for fixed auxiliary parameters. As noted in Section~\ref{sec:model}, any clustering cutoff $a^{-\beta}$ with $1/2<\beta<1$ ensures $1-G_{ij}=O_C(a^{-2\beta})$ (so $a\Delta_{ij}^2\to 0$) within each component and $a^2\Delta_{ij}^2\ge a^{2-2\beta}$ across distinct components; we fix $\beta=3/4$ below.

\subsection{Local score fluctuations and weighted tails}
For $i\in A$ and $U\sim\mathcal N(0,I_D)$, define
\begin{align*}
 L_{ij}&=a(v_j-v_i)^\top U-\tfrac12 da^2\|v_j-v_i\|^2,\\
 D_i(c)&=\sum_{j\in A} c_j e^{L_{ij}} .
\end{align*}
Writing $\partial_i=\partial/\partial c_i$ and recalling that $L_{ij}=d^{-1}\ln(f_j/f_i)$ evaluated at $x=da v_i+U$, factoring out $f_i(x)$ inside the integral defining $P_A(c)$ gives $(\sum_{j\in A} c_j f_j^{1/d})^d=f_i D_i(c)^d$. Differentiating with respect to $c_i$ and using $d-1=-b$ yields, for every nonzero $c\ge 0$,
\begin{equation}\label{eq:localid}
 P_A(c)=\E D_i(c)^d,\qquad
 \partial_i P_A(c)=d\,\E D_i(c)^{-b},
\end{equation}
where the first identity also holds at $c=0$ and one-sided derivatives at boundary points follow by dominating $D_i(c)^{-b}$ by a negative power of any positive summand. Let $\theta^A\in\Delta_A$ maximize $P_A$ over the simplex. Because the directional derivative from $\theta^A$ toward the point mass at any $i\in A$ is nonpositive, homogeneity of degree $d$ implies
\[
 \partial_i P_A(\theta^A)
 \le\sum_{j\in A}\theta_j^A\partial_j P_A(\theta^A)
 =d P_A(\theta^A),
\]
and hence
\begin{equation}\label{eq:station}
 \E D_i(\theta^A)^{-b}\le P_A(\theta^A)=g_A^b
 \qquad(i\in A).
\end{equation}
Crucially, \eqref{eq:station} holds even for coordinates with $\theta_i^A=0$, which will guarantee full error protection at zero-weight members.

The following lemma connects $P_A(c)$ directly to the pure-noise distribution of $U_A(c)$.

\begin{lemma}\label{lem:localtail}
For any fixed $u\in\R$ and uniformly bounded nonnegative weights $c=(c_i)_{i\in A}$ (where both $A\in\mathcal B$ and $c$ may vary with $a$),
\begin{align}
 \PP_0\{U_A(c)\ge e^u\}/q_t
 &=2e^{-du}P_A(c)+o(1),\label{eq:localtail}\\
 \E_0 F(U_A(c))/q_t
 &=2I_b P_A(c)+o(1),\label{eq:localF}
\end{align}
uniformly in $A$, $c$, and $G\preceq CI_n$ as $a\to\infty$.
\end{lemma}

For a singleton of weight $1$, \eqref{eq:localtail} reduces to the standard two-sided Gaussian tail ratio; for a multi-member component, the same geometric factor $P_A(c)$ governs both the tail probability \eqref{eq:localtail} and the expected rate functional \eqref{eq:localF}.

\begin{proof}
The case $c=0$ is immediate, so assume $c\ne 0$. Condition either on $X_i=t+y/a$ under $\PP_0$ or on $sX_i=t+y/a$ under $\PP_{i,s}$ (multiplying all scores by $s$ in the latter case). In both cases, the conditional score vector $(X_j)_{j\in A}$ is realized by
\[
 G_{ij}(t+y/a)+(v_j-G_{ij}v_i)^\top U .
\]
For $y$ in any fixed compact interval $[-R,R]$, all coordinates $j\in A$ are positive with probability $1-o(1)$, and on that event
\[
 y_j=y+L_{ij}+(1-G_{ij})\bigl[a v_i^\top U-(at-da^2)-y\bigr].
\]
Because $1-G_{ij}=O_C(a^{-3/2})$ and $at-da^2=O(\ln a)$, the final remainder is bounded in magnitude by $O_C(a^{-3/2})\bigl(a|v_i^\top U|+O(\ln a)+R\bigr)=o_{\PP}(1)$, where $o_{\PP}(1)$ denotes convergence to zero in probability under the conditional law. Thus $\ln U_A(c)=y+\ln D_i(c)+o_{\PP}(1)$ simultaneously on $[-R,R]$ using the same Gaussian vector $U$. (A related transition for maxima of Gaussian vectors as correlations approach $1$ appears in \cite{hr}; here we require weighted sums and coordinatewise risk bounds.)

To prove \eqref{eq:localtail} without double counting across members of $A$, decompose the exceedance indicator into a partition of unity via shares $c_i e^{y_i}/U_A(c)$ (omitting indices with $c_i=0$). By symmetry, either sign of $X_i$ induces the same conditional law of the magnitudes, so we integrate each share against the normalized density \eqref{eq:dens} using the coupling above. On any compact interval $[-R,R]$, replacing $\ind{U_A(c)\ge e^u}$ by $\ind{y+\ln D_i(c)\ge u}$ changes the integral by $o(1)$ because for each realization of $U$, the set $\{y:|y+\ln D_i(c)-u|\le\delta\}$ has Lebesgue measure at most $2\delta$. Moreover, the shares are bounded by $1$ and their relative perturbations vanish in probability: shifting all exponents by at most $\epsilon$ confines the ratio of the two weighted sums to $[e^{-\epsilon},e^\epsilon]$, even if some positive weights approach zero.

For the tails outside $[-R,R]$, note that on the event $\{U_A(c)\ge e^u\}$ the $i$th share is bounded by $\min(1,c_i e^{y-u})$, and the same bound holds for the approximating share $c_i/D_i(c)$ on $\{y+\ln D_i(c)\ge u\}$. Combined with \eqref{eq:dens}, this supplies uniform integrable majorants proportional to $e^{by/2}$ as $y\to -\infty$ and $e^{-dy/2}$ as $y\to +\infty$ for large $a$. Up to a uniform $o(1)$ error, the normalized probability therefore equals
\[
 \sum_{i\in A} 2d\int_{\R}e^{-dy}
 \E\left[\frac{c_i}{D_i(c)}\ind{y+\ln D_i(c)\ge u}\right]\dd y
 =2e^{-du} P_A(c),
\]
by \eqref{eq:localid} and homogeneity.

To deduce \eqref{eq:localF}, integrate \eqref{eq:localtail} against $F'(v)$ at $v=e^u$. Justifying dominated convergence requires a uniform integrable envelope in $v$: observing that $U_A(c)\ge v$ implies $e^{y_j}\ge v/K$ for some $j\in A$ (with $K=\sum_{j\in A}c_j$ bounded), dropping the quadratic term in \eqref{eq:dens} bounds $\PP_0\{U_A(c)\ge v\}/q_t$ by a constant multiple of $v^{-t/a}$, which is uniformly integrable against $F'(v)$ near $v=0$ for large $a$, while $F'(v)=(1+e^v)^{-1}$ decays exponentially as $v\to\infty$.
\end{proof}

\subsection{Dependence above the threshold}
Scores in distinct components need not be independent. For example, taking orthogonal vectors $u_1,u_2$ and $u_3=(u_1+u_2)/\sqrt2$ yields three singleton components for large $a$, yet the first two scores determine the third, making the joint law singular with respect to the product of component marginals. Because only components crossing a threshold near $t$ enter our analysis, adding a tiny independent Gaussian perturbation yields a relative-entropy bound that accounts both for active values and for all unrevealed components staying below threshold.

\begin{lemma}\label{lem:sparse}
Let $\widetilde X=X+a^{-4}Z'$ under $\PP_0$, where $Z'\sim\mathcal N(0,I_n)$ is independent of $X$. Fix $u\in\R$ and $T=t+u/a$. For each component $A\in\mathcal B$, reveal $\widetilde X_A$ if $\max_{i\in A}|\widetilde X_i|\ge T$ and output a null symbol otherwise. Writing $P$ for the distribution of the revealed record and $P^\otimes$ for the product of its component marginals, we have
\[
 D_{\rm KL}(P\Vert P^\otimes)/H=O(1/a)
\]
in natural units.
\end{lemma}

The proof in Appendix~\ref{app:sparse} splits the log-density ratio into the two terms of \eqref{eq:KLsplit}, bounding the active-value contribution by $O(a^{40}H e^{-c\sqrt a})$ and the non-exceedance contribution by $O(H/a+a^5 q_t H)$ after absorbing an exponentially small term. Thus, even though $D_{\rm KL}(P\Vert P^\otimes)$ itself may grow, its ratio to $H$ vanishes.

Since the encoder may choose $W$ using the unperturbed vector $X$, we bound the expected absolute change. For any fixed compactly supported Lipschitz function $f$, let $f_a(x)=f(a(|x|-t))$ or $f_a(x)=f(a(|x|-t))\sgn x$. In either case,
\[
 \E_0\bigl|f_a(\widetilde X_i)-f_a(X_i)\bigr|=o(q_t).
\] Specifically, on the event $\{|Z'_i|\le a^2\}$ the rescaled score shifts by at most $1/a$, the enlarged compact support has probability $O(q_t)$ with no sign flips occurring on it for large $a$, and the complementary event $\{|Z'_i|>a^2\}$ has probability $o(q_t)$.

\subsection{The choice of weights in the converse}
Recall from Section~\ref{sec:con} that every feasible code satisfies $\E_0[V(X_i)E_i(W)]\le D_a$ for each $i\in[n]$. By Lemma~\ref{lem:localtail} and \eqref{eq:limit}, offsetting the expected value of $F(U_A(c))$ by the weighted penalty on component $A$ gives, in units of $q_t$,
\[
 2I_b P_A(c)-\frac{2d}{b}\sum_{i\in A}c_i .
\]
Factoring $c=r\theta$ with $r>0$ and $\theta\in\Delta_A$ separates the relative allocation from the overall scale: for fixed $r$, $P_A(r\theta)$ is maximized at $\theta=\theta^A$ with value $r^d g_A^b$, and differentiating in $r$ gives the optimal scale $r=\la g_A$. We therefore choose the uniformly bounded weights
\[
 c_i^0=\la g_A\theta_i^A,\qquad i\in A.
\]

We show that the resulting lower bound holds even for decoders that assign different signs to members of the same component. For $R>1$, let $\chi_R$ be the piecewise linear cutoff equal to $1$ on $[-R,R]$, $0$ outside $[-R-1,R+1]$, and linear on the transitions. Apply Lemma~\ref{lem:sparse} with $u=-R-1$, write $\tilde y_i=a(|\widetilde X_i|-t)$ and $z_i=c_i^0 e^{\tilde y_i}\chi_R(\tilde y_i)$, and define for each fixed row $w\in\cW$
\[
 S_w=\sum_{A\in\mathcal B}\left[F\!\left(\sum_{i\in A}z_i\right)
 -\sum_{i\in A}z_i\ind{w_i\ne\sgn\widetilde X_i}\right].
\]
Unrevealed components contribute zero, so $S_w$ is a function of the revealed record. Under the product law $P^\otimes$, reversing the signs of all scores within a single component $A$ preserves the distribution; writing $v=\sum_{i\in A}z_i$ and $x\in[0,v]$ for the mismatch sum on $A$, the reversed mismatch sum is $v-x$, so convexity yields
\[
 \tfrac12\bigl(e^{-x}+e^{-(v-x)}\bigr)\le\tfrac12(1+e^{-v})=e^{-F(v)},
\]
and hence $\E_{P^\otimes}e^{S_w}\le 1$ by independence across components. For any $B$-bit code, applying the Donsker--Varadhan inequality to $\max_{w\in\cW} S_w$ (which depends only on the revealed record, even though the encoder's chosen row $W$ may depend on the full unperturbed record and private randomness) gives
\begin{align*}
 \E_0 S_W&\le\E_P\max_{w\in\cW} S_w\\
 &\le D_{\rm KL}(P\Vert P^\otimes)
 +\ln\E_{P^\otimes}e^{\max_{w\in\cW} S_w}\\
 &\le o(H)+B\ln 2,
\end{align*}
using $e^{\max_w S_w}\le\sum_{w\in\cW}e^{S_w}$ and $|\cW|\le 2^B$.

For fixed $R$, removing the perturbation via the Lipschitz estimate following Lemma~\ref{lem:sparse} and noting that $e^{y_i}=(1+o(1))V(X_i)$ on the support of $\chi_R$ bounds the expected mismatch penalty by $D_a\sum_i c_i^0+o(H)$. Removing the cutoff $\chi_R$ from the positive term $F(\sum_{i\in A}z_i)$ incurs at most $H\,o_R(1)$ (where $o_R(1)\to 0$ as $R\to\infty$ after the large-system limit), as seen from \eqref{eq:dens} by applying the Lipschitz bound $F(v)\le v/2$ on the lower tail and bounding $F(v)\le\ln 2$ on the upper tail. Applying Lemma~\ref{lem:localtail}, \eqref{eq:limit}, and $P_A(c^0)=\la^d g_A$, and then sending $R\to\infty$, we obtain
\begin{align*}
 B\ln 2 &\ge q_t\sum_{A\in\mathcal B}\left[2I_b P_A(c^0)-\frac{2d}{b}\sum_{i\in A} c_i^0\right]-o(H)\\
 &=2\la q_t\sum_{A\in\mathcal B} g_A-o(H).
\end{align*}
Combined with the column-separation lower bound in \eqref{eq:lo}, this establishes the converse half of Theorem~\ref{thm:exact}.

\subsection{Counting the signs to be stored}
In place of $y_i$ in Section~\ref{sec:sharp}, the encoder bins components by $x_A=\ln U_A(c)$. For weights $0<c_*\le c_i\le c^*<\infty$, write $\bar P=n^{-1}\sum_{A\in\mathcal B} P_A(c)$ (restricting $c$ to $A$) and $\nu(J)=2d\int_J e^{-dv}\dd v$.

\begin{lemma}\label{lem:groupcount}
Under the hypotheses of Theorem~\ref{thm:exact} with $H\to\infty$, let $0<c_*\le c_i\le c^*<\infty$ and $J=[u,v)$ ($u\in\R$, $v\in(u,\infty]$). Given $Y=sX_i=t+y/a$, uniformly over $y$ in any compact interval and all states $(i,s)$,
\begin{equation}\label{eq:groupcount}
 H^{-1}\#\{A\in\mathcal B:x_A\in J\}=\bar P\,\nu(J)+o_{\PP}(1).
\end{equation}
\end{lemma}

\begin{proof}
Start with $J=[u,\infty)$ under $\PP_0$. By \eqref{eq:localtail}, its mean count is $(2e^{-du}\bar P+o(1))H$. Replacing $X$ by $\widetilde X=X+a^{-4}Z'$ changes $x_A$ by at most $1/a$ unless $\max_{j\in A}|Z'_j|>a^2$. For each $A$, this exception has probability at most $2|A|Q(a^2)=o(q_t)$. Applying \eqref{eq:localtail} at $u\pm\delta$ and then letting $\delta\downarrow 0$ shows that the exceedance indicator changes with probability $o(q_t)$ uniformly in $A$. Summing over $A$ bounds the expected absolute difference between the two counts by $o(H)$.

Apply Lemma~\ref{lem:sparse} with a fixed $u_0<u-\ln(c^*\lfloor C\rfloor)$ and reveal threshold $T=t+u_0/a$. For any unrevealed component $A$, the perturbed sum is at most $c^*|A|e^{u_0}<e^u$, so the revealed record determines the perturbed count. Under $P^\otimes$, it is a sum of independent indicators with mean $O(H)$, so deviations by $\epsilon H$ have probability at most $2e^{-c_\epsilon H}$. Since $P(E)\ln(1/P^\otimes(E))\le D_{\rm KL}(P\Vert P^\otimes)+\ln 2$, Lemma~\ref{lem:sparse} makes the same event $o(1)$ under $P$; equal marginals give equal means, and removing the perturbation yields $\PP_0$-concentration.

Given $Y=t+y/a$, call the component containing $i$ the \emph{true component}, and any other component \emph{exceptional} for $i$ if it contains $j$ with $|G_{ij}|>a^{-3}$. There are $O_C(a^6)$ exceptional components. By \eqref{eq:localtail}, their expected contribution to the exceedance count under $\PP_0$ is $O(a^6q_t)=o(1)$. Conditionally, $x_A\ge u$ needs $|X_j|\ge t-O(1/a)$ for some $j\in A$; since $1-r\ge a^{-3/2}/2$ ($r=|G_{ij}|$) outside the true component, the standardized gap satisfies $(t(1-r)-O(1/a))/\sqrt{1-r^2}\ge c'a^{1/4}$, so a union bound over exceptional members gives conditional probability $O_C(a^6)\exp(-c\sqrt a)=o(1)$. The true component contributes at most $1$. Coupling the remaining components to $X^0\sim\mathcal N(0,G)$ via $X_j^0+G_{ij}(s(t+y/a)-X_i^0)$ shifts their log scores by $O(1/a)$ on $\{|X_i^0|\le a\}$; sandwiching at $u\pm\delta$ proves \eqref{eq:groupcount} for half-lines, and subtraction covers finite intervals.
\end{proof}

\subsection{Choosing the sign and its accuracy}
Assign one table column to each component $A$, prescribing the sign of its largest absolute score (ties by index); the decoder reads the component column and restores orientation. For fixed $R_0$, a wrong prescribed sign on $\{Y\ge t-R_0/a\}$ requires $s(X_i-X_j)\ge 2(t-R_0/a)$ for some $j\in A$, which has mean $a(1-G_{ij})=O(a^{-1/2})$ and variance $2(1-G_{ij})=O(a^{-3/2})$ (zero if $G_{ij}=1$), hence probability $o(p)$.

Fix small $\delta\in(0,1)$ and put $c_i=(1+\delta)c_i^0+\delta$, so even members with $\theta_i^A=0$ can trigger threshold crossing while $1+\delta$ creates discretization slack. Let $q(x)=(1+\exp(e^x))^{-1}$ (Section~\ref{sec:alloc} at $\lambda=1$). For the true component $A$, the coupling in Lemma~\ref{lem:localtail} and bounded $q'$ give $\E_{i,s}[q(x_A)\mid Y=t+y/a]=\E q(y+\ln D_i(c))+o(1)$ uniformly on compact intervals, and \eqref{eq:station} with $\la^b=bI_b$ gives
\begin{equation}\label{eq:personal}
 b\int_{\R} e^{by}\E q(y+\ln D_i(c))\dd y
 =b I_b\,\E D_i(c)^{-b}\le (1+\delta)^{-b}
\end{equation}
separately for every signal state.

To identify members exhausting the original budget, set $\theta=\theta^A$, $P=P_A(\theta)$, $\alpha=1/d$, $S_A=\sum_{j\in A}\theta_j f_j^\alpha$, and $h_A=S_A^{1/\alpha}/P$. Since $D_i(\theta)=S_A/f_i^\alpha$ under $f_i$, we have $\int f_i^\alpha h_A^{1-\alpha}=P^{\alpha-1}\E D_i(\theta)^{-b}$. Using $c^0=\la g_A\theta$ and $g_A^b=P$, with $D_\alpha(f\Vert h)=(\alpha-1)^{-1}\ln\int f^\alpha h^{1-\alpha}$ and $C_\alpha(\mathsf W_A)=\ln g_A$,
\begin{align*}
 b I_b\,\E D_i(c^0)^{-b}&=\frac{\E D_i(\theta)^{-b}}{P}\\
 &=\exp\!\big((\alpha-1)[D_\alpha(f_i\Vert h_A)-C_\alpha(\mathsf W_A)]\big)\le 1
\end{align*}
by \eqref{eq:station}. By homogeneity the $\theta$-average equals $1$, so active members ($\theta_i>0$) achieve equality while zero-weight members remain protected. This also identifies $h_A$ as the R\'enyi center of $\mathsf W_A$ \cite{nak}: for any density $h$, the $\theta$-average of $\exp((\alpha-1)D_\alpha(f_i\Vert h))$ is $P^\alpha\int h_A^\alpha h^{1-\alpha}\ge P^\alpha$, showing that the minimax R\'enyi radius is $C_\alpha(\mathsf W_A)$, attained by $h_A$.

For example, take three coplanar directions at angles $-3/a,0,3/a$ with $\eta=0.64$. After translation by the middle mean, the three means converge as $a\to\infty$ to collinear points with coordinates $-0.6,0,0.6$ along the tangent. In this limiting channel, take $\theta=(1/2,0,1/2)$ and write $P=P_A(\theta)$. Symmetry and homogeneity give ratio $1$ for both outer directions. Using the larger of the two outer densities in the integral gives $P\ge 2^b\Phi(0.6)$ ($\Phi=1-Q$). For the middle direction, $D_2(\theta)=e^{-0.9}\cosh(3U)$ ($U\sim\mathcal N(0,1)$); using $\cosh x\ge e^{|x|}/2$, $\varphi(u)\le\varphi(0)$, and $\Phi(0.6)\ge 1/2+0.6\varphi(0.6)$ gives
\[
 \frac{\E D_2(\theta)^{-b}}{P}\le\frac{e^{0.72}\sqrt{2/\pi}}{2.4\,\Phi(0.6)}<0.976.
\]
By \eqref{eq:localid} and concavity, the outer directions alone set the radius. Quadrature gives a limiting middle ratio of approximately $0.67412$. In the original channel the middle ratio converges to this value by dominated convergence, while the outer ratios remain equal to $1$ by symmetry and homogeneity. Thus $\theta$ is also optimal for all sufficiently large $a$.

Finally, since $P_A(c^0)=\la^d g_A$ and $P_A(c)\le (1+\delta)^d P_A(c^0)+|A|\delta^d$, evaluating the Section~\ref{sec:sharp} rate integral at $\lambda=1$ yields
\begin{equation}\label{eq:groupcost}
 2d\bar P\int_{\R}e^{-dx}[\ln 2-h(q(x))]\dd x
 =2bI_b\bar P\le 2\la\gamma_a+O(\delta^d).
\end{equation}

\subsection{From component scores to requests}
Given $\xi>0$ in nats per unit of $H$, pick $\delta\in(0,1)$ making the remainder in \eqref{eq:groupcost} below $\xi/8$, and $\rho>0$ with $\rho\ln 2<\xi/8$. Partition $[-R,R)$ into finite intervals $J_j$, setting $m_j=\bar P\nu(J_j)+\tau$ and $q_j=\sup_{x\in J_j}q(x)$. In each $J_j$, request signs for up to $\floor{m_j H}$ components with $x_A\in J_j$, prioritizing largest $\max_{i\in A}|X_i|$; for $x_A\ge R$, request exact signs in the same order up to $L=\ceil{\rho H}$; ignore $x_A<-R$ (ties by index).

Set $R_0=R+|\ln\delta|+1$, choosing $R$ large so that $2\bar P e^{-dR}<\rho/2$ uniformly, $D_C e^{-dR_0}<\rho/4$ in \eqref{eq:decay}, and $e^{-b(R+\ln\delta)}<\tfrac14[1-(1+\delta)^{-b}]$. With $S=\sum_j m_j[\ln 2-h(q_j)]+\rho\ln 2$ and $\omega$ the maximum oscillation of $q$ on a finite bin, refining the mesh and choosing $\epsilon,\tau>0$ small ensures
\begin{align}
 S&<2\la\gamma_a+\xi/2,\label{eq:budget}\\
 (\epsilon+\omega)(e^{bR_0}-e^{-bR_0})
 &<\tfrac14[1-(1+\delta)^{-b}].\label{eq:omega}
\end{align}
All auxiliary parameters are uniform since $\bar P$ is uniformly bounded above and away from zero (capacities $m_j$ may depend on the public directions).

\subsection{One table for the components}
Apply the table rule of Section~\ref{sec:transition} to the component columns: draw $N$ independent fair rows and their negatives, with fixed large $k$ and
\begin{equation}\label{eq:pairs}
 N=\left\lceil (H+2)^k\max\bigl\{e^{HS},\,2^{L}\ln(2n)\bigr\}\right\rceil .
\end{equation}
As in Section~\ref{sec:transition}, this covers every exact part with probability $1-o(1)$ and makes any fixed full request bad with probability at most $e^{-H^2}$ (for $H>a$, multiply $N$ by $\ceil{\ln(2n)}$ to make every full request good by Lemma~\ref{lem:cover}, adding $o(H)$ bits).

For $H\le a$, put $\mathcal M_0=\{|a(Y-t)|\le R_0\}$ and let $F_{i,s}$ be the probability given $\mathcal M_0$ in state $(i,s)$ that the request is bad and includes no component exceptional for $i$ (used only in the analysis). By the row-pair swapping invariance of Section~\ref{sec:transition}, $\E_{\rm table}[F_{i,s}\mid\text{true col}]\le e^{-H^2}$ identically. Exceptional columns do not affect $F_{i,s}$. For a nonexceptional component $A$ other than the true one, a request for $A$ requires $|X_j|\ge t-K_0/a$ for some $j\in A$. Given $Y=w$ with $|a(w-t)|\le R_0$, each such $X_j$ is Gaussian with mean $sG_{ij}w=O(a^{-2})$ and variance at most $1$. The request probability is therefore at most $2|A|Q(t-K_1/a)\le Kq_t$ uniformly in $w$. Averaging over $w$ on $\mathcal M_0$ gives the same bound on the sensitivity of $F_{i,s}$ to column $A$. Applying McDiarmid's inequality conditional on the true column and averaging over it yields $\PP_{\rm table}\{F_{i,s}>e^{-H^2}+1/H\}\le\exp\{-2n/(K^2 H^4)\}=o(1/n)$. A union bound over $2n$ states fixes one table covering every exact part with $\max_{i,s}F_{i,s}=o(1)$; since Lemma~\ref{lem:groupcount}'s proof bounds the conditional probability of requesting an exceptional component by $o(1)$, restoring exceptional requests keeps the conditional bad-request probability $o(1)$ uniformly.

\subsection{Risk and length}
Set $T_-=t+(-R-\ln\delta)/a$ and $T_+=t+R_0/a$. Charging $\{Y<T_-\}$ as an error costs $(e^{-b(R+\ln\delta)}+o(1))p$, and on $\{Y\ge T_-\}$ we have $x_A\ge a(Y-t)+\ln\delta\ge -R$ for the true component. On $\mathcal M=\{T_-\le Y<T_+\}\subseteq\mathcal M_0$, bad requests and bin overflows contribute $o(p)$ (since $\PP_{i,s}(\mathcal M_0)=O_{R_0}(p)$ and by Lemma~\ref{lem:groupcount}); integrating the remaining conditional error $q(x_A)+\omega+\epsilon$ over $[-R_0,R_0]$ via \eqref{eq:true} and \eqref{eq:personal} gives $\PP_{i,s}(W_i\ne s,\mathcal M)/p\le (1+\delta)^{-b}+(\omega+\epsilon)(e^{bR_0}-e^{-bR_0})+o(1)$. On $\{Y\ge T_+\}$, omitting the true component from the exact bin forces at least $L$ competing coordinates to reach $Y$, contributing $o(p)$ via the count bound of \eqref{eq:miss} (mean below $\rho H/2$, denominator $\Theta(Ha)$, numerator $O_{R_0}(ap)$). Combining with the $o(p)$ sign-prescription error on $\{Y\ge T_-\}$ and \eqref{eq:omega} gives $\max_{i,s}\PP_{i,s}(W_i\ne s)/p\le (1+\delta)^{-b}+\tfrac12[1-(1+\delta)^{-b}]+o(1)<1$.

Before the $H>a$ enlargement (which adds $o(H)$ bits when used), the $2N$ rows in \eqref{eq:pairs} use at most $\max\{HS/\ln 2,\,L+\Lambda_n\}+O(\log(H+2))$ bits. Since $L\le\rho H+1$ and $\rho\ln 2<\xi/8$, \eqref{eq:budget} gives $\bstar(p)\le\max\{K_\eta\gamma_a H,\Lambda_n\}+\xi H/\ln 2+o(H)$. Pairing with the converse of this section and \eqref{eq:lo}, dividing the gap by $H$, and letting $\xi\downarrow 0$ yields the additive $o(H)$ law in Theorem~\ref{thm:exact}, completing its proof.

\subsection{Averaging over signal states}\label{sec:average}
Let $B_{\rm av}(p)$ be the minimum fixed length when the maximum in \eqref{eq:risk} is replaced by the uniform average $(2n)^{-1}\sum_{i,s}\PP_{i,s}(W_i\ne s)\le p$. Write $\mathbf 1_A$ for the all-ones vector on $A$, $S_a=n^{-1}\sum_{A\in\mathcal B}P_A(\mathbf 1_A)$, and $\bar\gamma_a=S_a^{1/b}$.

\begin{corollary}\label{cor:average}
Under the hypotheses of Theorem~\ref{thm:exact}, if $H\to\infty$ then $B_{\rm av}(p)=\max\{\rate\bar\gamma_a H,\Lambda_n\}+o(H)$, and if $H$ stays bounded then $B_{\rm av}(p)=\Lambda_n+O(1)$. Moreover, $\bar\gamma_a\le\gamma_a$, with equality iff the uniform law on each $A$ maximizes $P_A$ on $\Delta_A$ and $g_A/|A|$ is constant across components.
\end{corollary}
\begin{proof}
At least half the indices have sign-averaged error at most $2p$, hence both sign errors at most $4p$. Applying Section~\ref{sec:con}'s independent-set argument ($0<\rho<2\eta-1$) yields a constant fraction of columns with pairwise correlations at most $\rho$; since $Q(a\sqrt{(1+\rho)/2})>4p$ eventually, they must be distinct up to complementation, giving $B_{\rm av}(p)\ge\Lambda_n-O(1)$ and settling bounded $H$ by \eqref{eq:up}.

For the sign converse, \eqref{eq:tilt} gives $\sum_i\E_0[V(X_i)E_i(W)]\le nD_a$. Assigning every coordinate common weight $r>0$ in the truncated converse bounds the penalty by $rnD_a+o(H)$, and Lemma~\ref{lem:localtail}, homogeneity, and \eqref{eq:limit} give
\[
 B\ln 2\ge H\left(2 I_b r^d S_a-2dr/b\right)-o(H),
\]
maximized at $r_*=\la S_a^{1/b}$ with value $2r_* H$. Concavity of $x^d$ and subadditivity give $|A|^d\le P_A(\mathbf 1_A)\le |A|$, keeping $r_*$ in a compact subinterval of $(0,\infty)$.

For achievability, set $r=(1+\delta)r_*$ ($\delta>0$). Summing \eqref{eq:localid} by homogeneity gives $\sum_{i\in A}\E D_i(\mathbf 1_A)^{-b}=P_A(\mathbf 1_A)$, so the mean error integral in \eqref{eq:personal} across all $n$ positions is $(bI_b/n)\sum_A\sum_{i\in A}\E D_i(r\mathbf 1_A)^{-b}=bI_b r^{-b}S_a=(1+\delta)^{-b}$, at rate $2bI_b r^d S_a=2r_*(1+\delta)^d$ nats per unit of $H$. Fixing $\ell\in(0,1)$ below the lower bound on $r$ and replacing $\ln\delta$ by $\ln\ell$ in $R_0,T_-$, Lemma~\ref{lem:groupcount} and the bad-request and high-score bounds remain uniform. Averaging the middle-range integrals gives average error divided by $p$ at most $(1+\delta)^{-b}+\epsilon'+o(1)$ and length at most $\max\{2r_*(1+\delta)^d H/\ln 2,\Lambda_n\}+\epsilon' H+o(H)$ for any $\epsilon'>0$; choosing $\epsilon'<1-(1+\delta)^{-b}$ and letting $\epsilon',\delta\downarrow 0$ yields the upper bound.

Finally, homogeneity and H\"older's inequality give
\[ S_a=n^{-1}\sum_A |A|^d P_A(\mathbf 1_A/|A|)\le n^{-1}\sum_A |A|^d g_A^b\le\gamma_a^b, \]
with the stated equality conditions.
\end{proof}

Both equality conditions hold for orthogonal directions, and even when $\bar\gamma_a<\gamma_a$ the leading lengths agree whenever $\Lambda_n$ dominates both sign costs. To interpret $\gamma_a$ and $\bar\gamma_a$, let $\mathsf W_a$ output the component label $A\ni i$ and a sample from $f_i$ on input $i\in[n]$, and write $\pi_A$ for the unnormalized restriction of an input law $\pi$ to $A$. Disjoint component labels give $\exp I_\alpha(\pi,\mathsf W_a)=[\sum_A P_A(\pi_A)]^{1/b}$ ($\alpha=1/d$). Maximizing over component masses $w_A$ at $w_A=g_A/\sum_B g_B$ and comparing with the uniform input $\pi_{\rm u}$ yields $\exp C_\alpha(\mathsf W_a)=n\gamma_a$ and $\exp I_\alpha(\pi_{\rm u},\mathsf W_a)=n\bar\gamma_a$, recovering the disjoint-output union-of-channels capacity formula \cite{nak}.

For example, if half the positions are singletons and half occur in groups of eight identical directions (distinct groups mutually orthogonal), then $\gamma_a=9/16$ and $\bar\gamma_a=((1+8^{-b})/2)^{1/b}$. At $\eta=0.64$, the uniform weight $r_*$ gives error integrals $1/S_a\simeq 1.681$ on singletons and $8^{-b}/S_a\simeq 0.319$ on replicated directions (averaging to $1$, but violating worst-state risk on singletons). Along $H/\Lambda_n\to 1.18$, worst-state length in units of $\Lambda_n$ tends to $\approx 1.042$, whereas average-risk length tends to $1$, placing the same directions on opposite sides of the transition.

\subsection{Storage for the public table}\label{sec:storage}
Directly implementing Theorem~\ref{thm:exact} stores up to $n2^B$ signs, growing exponentially in $H$ when $H\gg\Lambda_n$. Partitioning the directions into balanced blocks of whole components preserves the first-order message length while reducing public table memory to quasi-linear size in $n$.

\begin{corollary}\label{cor:storage}
The first-order message length in Theorem~\ref{thm:exact} is attainable with public sign tables and addressing metadata occupying at most $n(\log_2 n)^{2+o(1)}$ bits in total (excluding the given directions and real-valued parameters).
\end{corollary}
\begin{proof}
Give component $A$ weight $\omega_A=K_\eta Q(t)g_A$, let $W_{\rm tot}=\sum_A\omega_A=K_\eta\gamma_a H$, and set $J=\max\{1,\floor{W_{\rm tot}/\Lambda_n}\}$. If $J=1$, then $W_{\rm tot}<2\Lambda_n$ and Theorem~\ref{thm:exact} directly gives a table with row indices of length at most $(2+o(1))\Lambda_n$.

For $J\ge 2$, greedily assign each whole component in turn to a block of minimum current weight. The spread between largest and smallest block weights never exceeds $\max_A\omega_A=O_C(Q(t))=o(1)$, so every block $j\in[J]$ has weight $W^{\rm blk}_j$ satisfying $\Lambda_n-o(1)\le W^{\rm blk}_j\le (1+1/J)\Lambda_n+o(1)$. With $n_j$ directions in block $j$ and $H_j=n_j Q(t)$, the inequality $W^{\rm blk}_j\le K_\eta H_j$ forces $\min_j H_j\ge(\Lambda_n-o(1))/K_\eta\to\infty$ and hence $\min_j n_j\to\infty$ uniformly across all $J$ blocks. Every block inherits the same amplitude $a\to\infty$, Gram bound $G_j\preceq CI_{n_j}$, and local components. Since $\Lambda_{n_j}\le\Lambda_n\le W^{\rm blk}_j+o(1)$, the uniformity of Theorem~\ref{thm:exact} yields block lengths $B_j=(1+o(1))W^{\rm blk}_j$ uniformly over $j\in[J]$.

Concatenating the messages of all blocks gives total length $(1+o(1))W_{\rm tot}$ for $J\ge 2$, while the decoder consults only the block containing the queried index, preserving statewise risk at most $p$ regardless of cross-block dependence. In either case $\max_j B_j\le(2+o(1))\Lambda_n$, so all sign tables occupy at most $\sum_j n_j 2^{B_j}\le n(\log_2 n)^{2+o(1)}$ bits, and storing block/column/orientation addressing plus offsets adds $O(n\log n)$ bits.
\end{proof}

\section{Finite lengths and a waveform example}\label{sec:examples}
\subsection{Bounds for orthogonal directions}
For $G=I_n$, $n=10^6$, $\eta=0.64$, and $a^2=2c\ln n$ (Table~\ref{tab:bounds}), at $c=10$ about $326$ noise scores exceed $t$ on average and $\bstar(p)\in[498,554]$. At $c=25$, $H$ drops to $0.053$, yet four bits give only $16$ rows---too few to distinguish $10^6$ columns---forcing at least five bits.

\begin{table}[!ht]
\centering
\caption{Storage bounds in bits for $G=I_n$, $n=10^6$, $\eta=0.64$, and $a^2=2c\ln n$. The exact-list bound uses $L$ signs; the last column gives the unrestricted interval from Proposition~\ref{prop:finite}.}\label{tab:bounds}
\small\setlength{\tabcolsep}{5pt}
\begin{tabular}{@{}rrrrrrrc@{}}\toprule
$c$ & $H$ & \shortstack{Dual/column\\LB} & \shortstack{Exact-list\\UB} & $\lambda$ & $L$ & \shortstack{$R_L/p$\\upper bound} & \shortstack{Prop.~\ref{prop:finite}\\$\bstar(p)$}\\\midrule
1 &111,162&146,454&165,721&0.5299&165,701&0.9999995&--\\
5 &7,011&10,466&11,403&0.5395&11,386&0.999950&--\\
10 &326.31&498&554&0.5414&541&0.996642&--\\
20 &0.931&5&11&0.5425&5&0.174744&$[6,7]$\\
25 &0.053&5&8&0.5428&3&0.033197&$[6,7]$\\\bottomrule
\end{tabular}
\end{table}

Here LB and UB denote lower and upper bounds. Column three takes the larger of the column bound and \eqref{eq:dual} at the listed numerically maximized $\lambda$ (rounded to four decimals). Since $F(0)=0$, integration by parts rewrites the expectation in \eqref{eq:dual} as
\[
 \int_0^\infty 2 Q\!\left(\frac{1}{a}\operatorname{arsinh}\frac{v e^{at}}{2\lambda}\right)\frac{\dd v}{1+e^v}.
\]
We lower-bound this integral conservatively by evaluating the decreasing $Q$ factor at right endpoints of a grid with $0$ and $240{,}001$ geometric points on $[10^{-13},48]$, integrating $(1+e^v)^{-1}$ analytically on each subinterval, dropping the positive tail beyond $48$, and rounding down. For $R_L$ in Proposition~\ref{prop:list}, integrating $\varphi(y-a)-\varphi(y+a)$ analytically over a grid on $[0,15]$ (spacing $\le 10^{-3}$, refined near $Q^{-1}(L/(2n))$ for large $L$) with $F_L$ evaluated at left endpoints plus $F_L(15)$ (upper sum) and right endpoints without remainder (lower sum) verifies $R_L<p<R_{L-1}$ in every row.

To tighten the exact-list UB over \eqref{eq:array}, apply the symmetric Lov\'asz local lemma \cite{gss} to $2^{B-1}$ independent fair rows and their negatives: pairing complementary patterns bounds the failure probability on a fixed $L$-subset by $2^{L-1}\exp(-2^{B-L})$, with dependency degree plus one at most $L\binom{n-1}{L-1}$. For $L\ge 2$, a covering table exists whenever
\[
 2^{B-L}\ge 1+(L-1)\ln 2+\ln L+(L-1)\big[1+\ln((n-1)/(L-1))\big],
\]
whose least integer solution $B$ appears in column four.

\subsection{Matching a prefix}
Adapting the number of matched signs to the record saves rows even at small lengths: order the six strongest scores by decreasing magnitude and match the longest realizable prefix of their signs.

\begin{proposition}\label{prop:finite}
Let $G=I_n$, $n=10^6$, $\eta=0.64$, and $a^2=2c\ln n$. One seven-bit table with longest-prefix matching meets the worst-state target for every $c\ge 20$. Hence $6\le\bstar(p)\le 7$ for $20\le c\le 25$, whereas at $c=20$ every feasible fixed-list code of Proposition~\ref{prop:list} needs at least nine bits.
\end{proposition}

At $c=20$, an encoder observing all magnitudes and only the top four signs incurs worst-state error at least $R_4>p$ even with unlimited storage (off the list, both signal signs induce identical data laws). Any fixed-list code of Proposition~\ref{prop:list} must thus cover at least five positions, requiring strictly more than $256$ rows on $10^6$ columns, whereas prefix matching succeeds with $128$ rows by leaving a small fraction of longer patterns unmatched (proved in Appendix~\ref{app:finite}; whether $64$ rows suffice at $c=20$ remains open).

\subsection{Polarity at an arrival time supplied later}\label{sec:wave}
Returning to the seismic-station setting of the Introduction, we test a practical fixed-length scheme on real waveform data under design-averaged class-balanced error (whereas Theorem~\ref{thm:exact} characterizes optimal worst-state codes) to check how closely the empirical rank of the true arrival governs the bit budget.

Over $\mathbb F_2$ (negative scores encoded as $1$, others as $0$), draw $A$ uniformly from invertible binary $n\times n$ matrices whose first column is all ones and $v$ independently and uniformly from $\mathbb F_2^n$, fixing both across records. With $A_B$ the first $B$ columns of $A$, each message $M\in\mathbb F_2^B$ yields answers $A_B M\oplus v\pmod 2$. Having column one all ones ensures closure under bit-flipping and keeps every row of $A_B$ nonzero, so the leading score is always kept. Scanning rows of $A_B$ in decreasing order of absolute score, the encoder retains each row increasing the $\mathbb F_2$-rank and solves the $B$ retained equations for $M$ \cite{fos}.

As derived in the supplementary material, given that the first $k-1$ rows of $A_B$ have rank $l$ ($1\le l\le B$), the probability over designs of retaining the $k$th row ($2\le k\le n$) is
\begin{equation}\label{eq:pivot}
 \frac{1-2^{l-B}}{1-2^{k-1-n}} .
\end{equation}
Iterating \eqref{eq:pivot} from rank $1$ yields the marginal retention probability $P_k(B)$. Letting $r$ be the score rank of the true arrival and $E_0$ its uncompressed error indicator, a retained row keeps error $E_0$ whereas a skipped row's unused offset bit makes the answer fair; averaging over designs with equal class weights gives
\begin{equation}\label{eq:forecast}
 \half+\E\bigl[(E_0-\half)P_r(B)\bigr].
\end{equation}

On a labeled Southern California seismic archive with $n=64$ candidate times per trace \cite{ross,sc}, the development block had uncompressed balanced error $e_0\simeq 3.802\%$. For target $e_0^{0.8}$, an orthogonal Gaussian model fitted to $e_0$ predicted $32$ bits, whereas substituting the empirical distribution of $(r,E_0)$ into \eqref{eq:forecast} predicted $7$ bits. Across two subsequent blocks with disjoint events, the balanced error averaged over $24$ designs first met the target at $8$ bits on both blocks. Window construction, the full proof of \eqref{eq:pivot}, and error curves (including a stricter target $\eta=0.90$ showing block-to-block sensitivity) appear in the supplementary material.

\section{Conclusion}\label{sec:conclusion}
We have determined the first-order fixed storage length $\max\{K_\eta\gamma_a H,\Lambda_n\}$ for delayed-index Gaussian sign detection under bounded Gram operator norm. Because the true signed score falls within $O(1/a)$ of $t$ with probability $O(p)$ in every state, reserving worst-case covering exclusively for scores well above $t$ while allowing a vanishing conditional failure probability near $t$ avoids the additive penalty forced by uniform request coverage (Proposition~\ref{prop:coverage}), with measurable gains already at short lengths (Proposition~\ref{prop:finite}). When directions are correlated on the $1/a$ scale, local sign sharing replaces $n$ by an effective count governed by the order-$1/(1-\sqrt\eta)$ R\'enyi capacity of an auxiliary Gaussian channel under worst-state risk and by its uniform-input Sibson mutual information under average risk.

While block partitioning cuts public table memory to $n(\log_2 n)^{2+o(1)}$ bits (Corollary~\ref{cor:storage}), constructing explicit, efficiently encodable and certifiable tables---and quantifying the impact of finite-precision score quantization---remains open. Further natural extensions include dictionaries with unbounded Gram norm (e.g., low-rank or power-law correlations), non-Gaussian or heavy-tailed noise, and the low-exponent regime $0<\eta\le 1/2$ where the column-separation barrier breaks down.

\appendix
\section{Dependence between the revealed components}\label{app:sparse}
In Lemma~\ref{lem:sparse}, even an unrevealed (null) symbol conveys information: besides the observed values on active components, the record reveals that every other component remained below threshold. To aggregate both contributions to the relative entropy across component pairs, we exploit the quadratic bound $\sum_{ij}G_{ij}^2\le Cn$, since a bound linear in $|G_{ij}|$ could grow far faster than $n$; sign symmetry provides the second factor of the correlation.

Write $\Sigma=G+a^{-8}I_n$ for the covariance matrix of the perturbed scores $\widetilde X$, let $\Sigma_0=\operatorname{diag}_{A\in\mathcal B}(\Sigma_{AA})$ be its block-diagonal part, and set $\Gamma=\Sigma-\Sigma_0$ for the off-block remainder. Throughout this appendix, $K$ denotes a positive constant that may vary from line to line, and $\|\cdot\|_F$ denotes the Frobenius norm. Along the linear interpolation $\Sigma_0+s\Gamma$ ($0\le s\le 1$), every principal submatrix has eigenvalues in $[a^{-8},C+1]$, and $\sum_{ij}\Gamma_{ij}^2\le Cn$.

Component $A$ is active if $\max_{i\in A}|\widetilde X_i|\ge T$, where $T=t+u/a$. Because coordinates in distinct components satisfy $1-|G_{ij}|\ge a^{-3/2}/2$, applying the Gaussian tail bound to the four signed sums $\pm\widetilde X_i\pm\widetilde X_j$ bounds the joint exceedance probability at $T$ uniformly along the interpolation by
\begin{equation}\label{eq:pair}
 4\exp\!\bigl\{-T^2/(1+a^{-8}+|G_{ij}|)\bigr\}
 \le q_t e^{-c\sqrt a}
\end{equation}
for some constant $c>0$ and all sufficiently large $a$: since $T^2=t^2+O(1)$, the exponent $T^2/(1+a^{-8}+|G_{ij}|)$ exceeds $t^2/2$ by at least a positive multiple of $\sqrt a$, absorbing the $O(t)$ factor from Mills' ratio. Because component sizes are bounded by $\lfloor C\rfloor$, a union bound extends \eqref{eq:pair} to any pair of distinct components.

Let $S$ be the union of all active components, $I=S^c$, and $x=\widetilde X_S$. Taking the reference measure for each fixed $S$ to be Lebesgue measure on the revealed coordinates and a point mass at the null symbol on $I$, the activity constraints on $x$ cancel and the log-density ratio splits as
\begin{equation}\label{eq:KLsplit}
 \ln\frac{\phi_{\Sigma_{SS}}(x)}{\phi_{(\Sigma_0)_{SS}}(x)}
 +\ln\frac{\PP_\Sigma\{\max_{i\in I}|\widetilde X_i|<T
                       \mid\widetilde X_S=x\}}
                 {\PP_{(\Sigma_0)_{II}}\{\max_{i\in I}|\widetilde X_i|<T\}},
\end{equation}
where $\phi_V$, $\PP_V$, and $\E_V$ denote the density, probability, and expectation under $\mathcal N(0,V)$. In the numerator of the second term, we condition solely on the values of $\widetilde X_S$ before imposing the non-exceedance constraint on $I$; empty index sets contribute zero.

\subsection{Density on the active set}
Expanding $-\ln\det$ around $(\Sigma_0)_{SS}$ produces no linear term because $\Gamma_{SS}$ has zero diagonal blocks, while the second derivative along the interpolation is bounded by $a^{16}\|\Gamma_{SS}\|_F^2$. For the quadratic form, conjugating the scalar inequality $(1+y)^{-1}\ge 1-y$ ($y>-1$) yields
\[
 \Sigma_{SS}^{-1}\succeq (\Sigma_0)_{SS}^{-1}
 -(\Sigma_0)_{SS}^{-1}\Gamma_{SS}(\Sigma_0)_{SS}^{-1}.
\]
Setting $\zeta_A=(\Sigma_0)_{AA}^{-1}\widetilde X_A\ind{A\ {\rm active}}$, the first term of \eqref{eq:KLsplit} is therefore bounded above by
\[
 O(a^{16})\|\Gamma_{SS}\|_F^2+\tfrac12\sum_{A\ne B}\zeta_A^\top \Gamma_{AB}\zeta_B.
\]
By \eqref{eq:pair}, the squared Frobenius norm contributes $O(a^{16}H e^{-c\sqrt a})$ in expectation. To extract a second factor of the off-block correlation from the double sum, we take expectations before bounding absolute values; summing over all active configurations $S$ leaves only the activity indicators inside $\zeta_A$ and $\zeta_B$.

For a fixed distinct pair $(A,B)$, write $r=\|\Gamma_{AB}\|_F$ and interpolate the joint covariance via $V(s)=(\Sigma_0+s\Gamma)_{A\cup B,A\cup B}$ for $s\in[0,1]$, keeping the integrand $\zeta_A^\top \Gamma_{AB}\zeta_B$ fixed. At $s=0$, its expectation vanishes by independence and oddness. Writing $V=V(s)$ and $V'=\mathrm dV/\mathrm ds$, the logarithmic derivative of the joint Gaussian density is
\[
 \tfrac12\bigl(x^\top V^{-1}V'V^{-1}x-\operatorname{tr}(V^{-1}V')\bigr),
\]
whose magnitude is at most $K a^{16}r(1+\|x\|^2)$ because the block dimension is bounded and $\|V^{-1}\|\le a^8$. Gaussian tail decay justifies differentiating under the integral sign on the fixed activity domain for each $a$. Since $|\zeta_A^\top \Gamma_{AB}\zeta_B|\le a^{16}r\|x\|^2$ and vanishes unless both $A$ and $B$ are active, the region $\|x\|\le a^2$ contributes at most $K a^{40}r^2 q_t e^{-c\sqrt a}$ in absolute value to the derivative of the expectation, while the bounded dimension and largest eigenvalue bound the tail $\|x\|>a^2$ by $K a^{32}r^2 e^{-c_1 a^4}$. Both bounds are quadratic in $r$; integrating over $s\in[0,1]$ and summing via $\sum_{A,B}\|\Gamma_{AB}\|_F^2\le Cn$ shows that the expected active term is at most $O(a^{40}H e^{-c_2\sqrt a})$ for some $c_2>0$.

\subsection{A smooth upper bound for the probability of no exceedances}
To control the second term of \eqref{eq:KLsplit} via covariance differentiation, we majorize the box indicator by a smooth exponential. For any covariance matrix $V$ on $I$, let $X\sim\mathcal N(0,V)$ and define
\[
 Z(V)=\E_V e^{-\Psi(X)},\qquad \Psi(x)=\sum_{i\in I}\psi(x_i),
\]
where $\psi$ is smooth, even, and convex, vanishes on $[-T,T]$, satisfies $0\le\psi''\le 2a^4$ everywhere, and has $\psi''=2a^4$ for $|x|\ge T+a^{-2}$ (constructed by integrating a smooth cutoff twice on $[0,\infty)$). Then $e^{-\Psi}$ dominates $\ind{\max_{i\in I}|x_i|<T}$. Under the block-product law $(\Sigma_0)_{II}$,
\begin{equation}\label{eq:soft}
 \ln Z\bigl((\Sigma_0)_{II}\bigr)-\ln\PP_{(\Sigma_0)_{II}}\{\max_{i\in I}|X_i|<T\}=o(H)
\end{equation}
uniformly over all unions $I$ of components: in each block, the excess mass is bounded by the sum of one-dimensional Gaussian integrals of $e^{-\psi}$ outside $[-T,T]$, each of size $O(a q_t)\cdot O(a^{-2})=o(q_t)$ by the density at $T$ and quadratic growth beyond $T+a^{-2}$, and since every block probability is $1-O(q_t)$, the log differences sum to $O(H/a)$.

Shifting the mean can only decrease the smooth expectation, because $m\mapsto \E_V e^{-\Psi(X+m)}$ is even and, by Pr\'ekopa's theorem \cite[Th.~3.3]{sw}, log-concave. Completing the square for the tilted measure $\dd\PP_{V,\Psi}\propto e^{-\Psi}\dd\PP_V$ therefore gives
\[
 \E_{V,\Psi}e^{h^\top X}
 =e^{h^\top Vh/2}\frac{\E_V e^{-\Psi(X+Vh)}}{Z(V)}
 \le e^{h^\top Vh/2}.
\]
Consequently, the exponential pairwise exceedance bound \eqref{eq:pair} continues to hold under $\PP_{V,\Psi}$ for every interpolated covariance $V$, and whenever the diagonal entries of $V$ are at most $1+a^{-8}$, the same moment-generating bound limits each tilted marginal tail at $T$ to $O(aq_t)$.

\subsection{Interpolating the off-block correlations}
We first compare the centered laws on $I$. Restricting $\Sigma_0$ and $\Gamma$ to $I$, set $V_s=\Sigma_0+s\Gamma$, $\ell(s)=\ln Z(V_s)$, $g=\nabla\Psi$, and $J=\nabla^2\Psi$ (which is diagonal), and let $\E_s$ and $\operatorname{Var}_s$ denote moments under the tilted measure $\PP_{V_s,\Psi}$. For smooth functions $f$ whose derivatives have polynomial growth, Gaussian covariance differentiation \cite{price} gives
\[
 \frac{\dd}{\dd s}\E_{V_s} f
 =\tfrac12 \sum_{ij}\Gamma_{ij}\E_{V_s}\partial_{ij}f.
\]
Since $\Gamma$ has zero diagonal, $\ell'(s)=\tfrac12\E_s[g^\top\Gamma g]$, and block sign symmetry yields $\ell'(0)=0$. Differentiating once more gives
\begin{align}
 \ell''(s)
 &=\tfrac12\sum_{ij}\Gamma_{ij}^2\E_s[J_{ii}J_{jj}]
    -\E_s[(\Gamma g)^\top J(\Gamma g)]\notag\\
 &\hspace{9mm}+\tfrac14\operatorname{Var}_s(g^\top\Gamma g).
 \label{eq:curv}
\end{align}
To verify \eqref{eq:curv}, note that contracting the fourth derivative of $e^{-\Psi}$ with $\Gamma_{ij}\Gamma_{kl}$ produces $(g^\top\Gamma g)^2$ from four first derivatives, $-4(\Gamma g)^\top J(\Gamma g)$ when a single second derivative joins one of the four cross pairs, and $2\sum_{ij}\Gamma_{ij}^2 J_{ii}J_{jj}$ from two second derivatives; any term with three coinciding indices forces a diagonal entry of $\Gamma$ and vanishes.

The negative quadratic term cancels the variance. Because the negative log-density of $\PP_{V_s,\Psi}$ has Hessian $A_s=V_s^{-1}+J$, applying the Brascamp--Lieb variance inequality \cite[(1.3)]{bl} to $g^\top\Gamma g$ (whose gradient is $2J\Gamma g$) yields
\begin{align*}
 \tfrac14\operatorname{Var}_s(g^\top\Gamma g)
 &\le \E_s\bigl[(\Gamma g)^\top J(V_s^{-1}+J)^{-1}J(\Gamma g)\bigr]\\
 &\le \E_s\bigl[(\Gamma g)^\top J(\Gamma g)\bigr].
\end{align*}
Here the final step uses the singular-value identity: $A_s^{-1/2}JA_s^{-1/2}\preceq I_{|I|}$ implies $J^{1/2}A_s^{-1}J^{1/2}\preceq I_{|I|}$ even when $J$ is singular. Only the first term in \eqref{eq:curv} remains; because its nonzero summands require coordinates in two distinct components to exceed $T$, the tilted version of \eqref{eq:pair} together with $\|J\|\le 2a^4$ yields $\ell''(s)\le O(a^8)n q_t e^{-c\sqrt a}=o(H)$ uniformly in $s\in[0,1]$. Integrating twice from $s=0$ gives
\begin{equation}\label{eq:inter}
 \ln Z(\Sigma_{II})\le\ln Z\bigl((\Sigma_0)_{II}\bigr)+o(H).
\end{equation}

\subsection{Conditioning on the revealed values}
It remains to incorporate conditioning on $\widetilde X_S=x$ in the numerator of \eqref{eq:KLsplit}. Under $\Sigma$, the conditional covariance on $I$ is the Schur complement $V_*=\Sigma_{II}-P_S$, where
\[
 P_S=\Sigma_{IS}\Sigma_{SS}^{-1}\Sigma_{SI}\succeq 0,\qquad
 \operatorname{tr}P_S\le (C+1)|S|,
\]
since $P_S\preceq\Sigma_{II}$ and $\operatorname{rank}(P_S)\le |S|$. Because $V_*^{-1}$ is a principal submatrix of $\Sigma^{-1}$, we have $V_*\succeq a^{-8}I_{|I|}$. By the mean-shift inequality established above, setting the conditional mean to zero only increases $\ln Z$. Interpolating along $V=\Sigma_{II}-sP_S$ ($0\le s\le 1$) gives
\begin{align*}
 \frac{\dd}{\dd s}\ln Z(\Sigma_{II}-sP_S)
 &=\tfrac12\E_{V,\Psi}\bigl[\operatorname{tr}(P_S J)-g^\top P_S g\bigr]\\
 &\le O(a^5 q_t)|S|,
\end{align*}
where the tilted marginal tail bound applies because the diagonal entries of $V$ are nonincreasing in $s$ and $J_{ii}=0$ whenever $|X_i|<T$. Integrating over $s\in[0,1]$ and combining with \eqref{eq:inter} and \eqref{eq:soft} bounds the second term of \eqref{eq:KLsplit} by $o(H)+O(a^5 q_t)|S|$ uniformly in $S$ and $x$. Since component sizes are uniformly bounded, $\E|S|=O(H)$. Taking expectations in \eqref{eq:KLsplit} therefore gives, for some constant $c_3>0$,
\[
 \frac{D_{\rm KL}(P\Vert P^\otimes)}{H}
 \le O\!\left(a^{40}e^{-c_3\sqrt a}+a^{-1}+a^5 q_t\right)
 =O(a^{-1}),
\]
where the final equality uses the exponential decay of $q_t=Q(t)$ in $a^2$. This establishes Lemma~\ref{lem:sparse} without imposing any lower bound on the growth rate of $H$.

\section{Exact length when a fixed list suffices}\label{app:fixed}
When $\ln n=o(a^2)$, a fixed number of competing observations suffices to pin down the exact optimal bit length away from isolated boundary values of $\eta$. Write $\operatorname{CAN}(k,n,2)$ for the minimum number of rows in a binary table that contains every sign pattern on every $k$-subset of its $n$ columns \cite{lawrence}.

\begin{proposition}\label{prop:fixed}
Let $G=I_n$ and fix an integer $k\ge 2$. If
\[
 1-\frac1k<\eta<1-\frac1{k+1},\qquad \ln n=o(a^2),
\]
then for all sufficiently large $a$ and $n$,
\[
 \bstar(p)=\ceil{\log_2\operatorname{CAN}(k,n,2)}.
\]
\end{proposition}
\begin{proof}
Suppose a table fails to realize some sign pattern on a $k$-subset of columns, and consider the $k$ signal states specified by these $k$ indices and their respective missing signs. Every row of the table makes at least one error among those $k$ states. Even with a randomized encoder, the sum of the $k$ conditional error probabilities averaged over encoder randomness is therefore at least $1$ at every observation point, so the worst-state risk is at least $1/k$ times the integral of the pointwise minimum of the $k$ state densities.

Integrating out the $n-k$ common orthogonal coordinates and reversing signs as needed maps the $k$ signal means to $a e_1,\ldots,a e_k\in\R^k$, where $e_j$ are the standard basis vectors. Their centroid $\bar\mu=(a/k)\mathbf 1$ lies at squared distance $a^2(1-1/k)$ from each mean. For any point $x$ in the Euclidean ball of radius $1/a$ around $\bar\mu$, expanding $\|x-a e_j\|^2=\|\bar\mu-a e_j\|^2+2(x-\bar\mu)^\top(\bar\mu-a e_j)+\|x-\bar\mu\|^2$ shows that each squared distance increases by at most $O(1)$ since $\|x-\bar\mu\|\le 1/a$ and $\|\bar\mu-a e_j\|\le a$. Integrating the pointwise minimum density over this ball of volume $\Theta(a^{-k})$ bounds the risk from below by
\[
 c_k a^{-k}\exp\bigl[-(1-1/k)a^2/2\bigr]
\]
for a constant $c_k>0$, which strictly exceeds $p=Q(a)^\eta$ for large $a$ because $\eta>1-1/k$. Every $k$-pattern must therefore appear in the table, proving the lower bound.

Conversely, take a minimal strength-$k$ binary covering array and match the signs of the $k$ largest absolute scores. If $Y>0$ and the active index $i$ is omitted, then at least $k$ competing noise coordinates satisfy $|X_j|\ge Y$, so choosing signs matching their observed signs produces $k$ signed noise coordinates whose average is at least $Y$. For any fixed $k$-subset and sign choice, this average is $\mathcal N(0,1/k)$ and independent of $Y$, so it exceeds $Y\sim\mathcal N(a,1)$ with probability $Q(a\sqrt{k/(k+1)})$. A union bound therefore bounds the error probability in every state by
\[
 Q(a)+2^k\binom{n-1}{k}Q\!\left(a\sqrt{k/(k+1)}\right)=o(p),
\]
using $\eta<1-1/(k+1)$ and $\ln n=o(a^2)$. Thus $\ceil{\log_2\operatorname{CAN}(k,n,2)}$ bits are achievable.
\end{proof}

\section{Proof of Proposition~\ref{prop:finite}}\label{app:finite}

Throughout this appendix, $G=I_n$, $n=10^6$, $\eta=0.64$, and $a=a_c=\sqrt{2c\ln n}$. Write $m=n-1$ and $u(y)=2Q(y)$. To quantify the cost of a mismatch at rank $r$, define
\begin{align*}
 D_r={}&\binom{m}{r-1}\int_0^\infty [\varphi(y-a)-\varphi(y+a)]\\
     &\quad{}\cdot u(y)^{r-1}(1-u(y))^{n-r}\dd y .
\end{align*}
Under pure noise, the $r$th largest absolute score $Z_r$ has density $2n\varphi(y)\binom{m}{r-1}u(y)^{r-1}(1-u(y))^{n-r}$. Since \eqref{eq:defs} gives $A_0 V(y)\varphi(y)=\varphi(y-a)-\varphi(y+a)$ for $y>0$, we have $D_r=A_0\E_0[V(Z_r)]/(2n)$, while the integral formula in Proposition~\ref{prop:list} yields $D_r=2(R_{r-1}-R_r)$ for the ranks used below.

\subsection{Missing triples and exact lists}
Under pure noise, conditional on the ordered magnitudes, the index permutation and signs are independent and uniform. In any table with at most $32$ rows, the less frequent sign in the leading column leaves at most $16$ matching rows and occurs with probability $1/2$ (breaking ties in advance). If no row matches, the leading triple is automatically missing; otherwise, restricted to the at most $16$ matching rows, the remaining $m$ columns fall into at most $J=2^{15}$ equivalence classes up to complementation. Letting $s_j$ denote the class sizes, Cauchy--Schwarz bounds the probability that the next two columns belong to the same class by
\[
 \frac{\sum_j s_j(s_j-1)}{m(m-1)}
 \ge\frac{m-J}{J(m-1)} .
\]
Because two columns in the same class are identical or complementary, at least half of their four sign pairs are missing. The probability of a missing leading triple is therefore at least $\delta=(m-J)/(4J(m-1))$. Whenever the leading triple is missing, every table row incurs a mismatch among the top three magnitudes, hence of weight at least $V(Z_3)$. Because this event is independent of the ordered magnitudes, \eqref{eq:tilt} bounds the average error from below by $Q(a)+\delta D_3$.

To rule out five bits across the entire range $20\le c\le 25$, put $L(x)=x\varphi(x)/(1+x^2)$ and $U(x)=\varphi(x)/x$, so that $L(x)<Q(x)<U(x)$ for all $x>0$. Restricting the integral in $D_3$ to $y=a/3+z$ with $|z|\le h=0.6$ centers the domain at the minimum of $\tfrac12(y-a)^2+y^2=a^2/3+3z^2/2$. Setting $a_-=a_{20}$, $a_+=a_{25}$, $y_\pm=a_\pm/3\pm h$, and $\Delta=2/3-\eta$, both $a^\eta e^{-\Delta a^2/2}$ and $y/(1+y^2)$ are decreasing on their respective ranges because $\Delta a_-^2>\eta$ and $y_->1$. Substituting $L(y)$ for $Q(y)$ inside $u(y)^2$, $U(y_-)$ for $Q(y)$ inside $(1-u(y))^{n-3}$, and $U(a)^\eta$ for $p$ yields
\begin{align*}
 \frac{\delta D_3}{p}
 &\ge 8h\delta\binom m2 (2\pi)^{(\eta-3)/2}
       a_+^\eta e^{-\Delta a_+^2/2-3h^2/2}\\
 &\quad{}\cdot\left(\frac{y_+}{1+y_+^2}\right)^2
       (1-e^{-2a_-y_-})[1-2U(y_-)]^{n-3}\\
 &>10.66,
\end{align*}
ruling out five bits throughout $20\le c\le 25$.

For the fixed-list codes of Proposition~\ref{prop:list}, we verify $R_4\ge D_5/2>p$ at $c=20$ (using $R_4-R_5=D_5/2$ and $R_5\ge 0$) via log-concavity of the integrand of $D_5$ on $y>0$: the density difference factors as $\varphi(y-a)(1-e^{-2ay})$, $Q$ is log-concave by the increasing normal hazard rate, and $1-2Q$ is positive and concave on $(0,\infty)$. At the grid points $y_j=9/2+jw$ with $w=3/20$ ($0\le j\le 10$), the integrand divided by $p$ is bounded below by
\begin{align*}
 f(y_j)={}&\binom m4\frac{\varphi(y_j-a)(1-e^{-2ay_j})}{U(a)^\eta}\\
 &{}\cdot[2L(y_j)]^4[1-2U(y_j)]^{n-5}.
\end{align*}
By log-concavity, the logarithm of the normalized integrand lies above the linear chord joining $\ln f(y_j)$ and $\ln f(y_{j+1})$ on each subinterval $[y_j,y_{j+1}]$, so Jensen's inequality gives
\[
 \frac{D_5}{2p}\ge
 \frac w2\sum_{j=0}^9\sqrt{f(y_j)f(y_{j+1})}>1.03 .
\]
Any feasible fixed list at $c=20$ must therefore contain at least five positions. Because every signed five-tuple of columns occurs among the five largest magnitudes with positive probability, the table must be a binary covering array of strength $5$. If eight bits sufficed, repeating rows would yield a strength-$5$ covering array with $256$ rows; since $2^{5-1}=16$ divides $256$, the Kleitman--Spencer bound \cite[bound 4.1.2]{lawrence} would require
\[
 4\binom{10^6}{3}\binom{32}{17}\le\binom{256}{17}.
\]
The left-hand side exceeds the right-hand side by a factor of $2.65058\ldots$, ruling out eight bits.

\subsection{One table for all larger amplitudes}
To guarantee uniform error control across all $n$ indices, we first construct a table indexed by all $N=2^{20}$ points of $\mathbb F_2^{20}$---whose translations permute the table rows---and then label the $n$ coordinates by distinct points of $\mathbb F_2^{20}$. Draw $64$ independent uniform linear forms $f$ on $\mathbb F_2^{20}$; each form contributes a row with entries $(-1)^{f(x)}$ together with its negative, for $128$ rows in total. Ordering scores by decreasing magnitude, the encoder selects the first row matching the longest realizable prefix of the top six signs (breaking ties by row index), and the decoder reads the entry at the supplied coordinate.

On the full space $\mathbb F_2^{20}$, let $M_r$ denote the fraction of missing sign patterns over all ordered $r$-tuples of distinct points with the final point and its sign held fixed. Translation by $z\in\mathbb F_2^{20}$ multiplies the row for $f$ by $(-1)^{f(z)}$ (merely swapping rows within selected complementary pairs), and global sign negation likewise permutes rows; hence $M_r$ does not depend on the fixed point or sign for any given table. Restricting from $N$ points to $n$ columns inflates the missing fraction by at most the ratio $A_r$ of the two tuple counts, giving
\begin{align*}
 A_r&=\prod_{j=1}^{r-1}\frac{N-j}{n-j},\\
 \E M_r&\le (1-2^{1-r})^{64}
             +\sum_{j=1}^{r-1}\frac{2^{j-1}-j}{N-j}=:b_r .
\end{align*}
Here the first term bounds the missing probability for affinely independent $r$-tuples (whose $r-1$ differences from the fixed point are linearly independent, so each complementary row pair realizes a given pattern with probability $2^{1-r}$), while the second term bounds the probability of affine dependence, since the affine span of $j$ affinely independent points contains $2^{j-1}-j$ additional points. Moreover, the bad event $E$ that some pair of distinct columns lacks a sign pattern occurs only if all $64$ linear forms agree on some nonzero difference, so $\PP(E)\le 2(N-1)2^{-64}$.

Let $\mathcal R$ denote the rank of $|X_i|$ in decreasing order of magnitude, and set $U_{r,c}=\PP_{i,s}(Y>0,\mathcal R\ge r)/p$ for $Y=sX_i$. Conditional on $Y>0$ and $\mathcal R=r$, the preceding $r-1$ indices are uniform without replacement with independent fair signs, while the sign at rank $r$ is $s$; for $r\le 6$, an error can occur only if the sign pattern through rank $r$ is missing. Define for each table
\[
 T_c=\frac{Q(a)}{p}+U_{7,c}+\sum_{r=3}^6 U_{r,c} A_r M_r .
\]
On the event $E^c$, the top two signs are always matched whenever $Y>0$. Bounding each rank probability $\PP_{i,s}(Y>0,\mathcal R=r)/p$ by its upper tail $U_{r,c}$ yields $\PP_{i,s}(W_i\ne s)/p\le T_c$ simultaneously for all $2n$ states.

\subsection{Upper bounds on rank probabilities}
Put $t_j=a/(j+1)$ for positive integers $j$. For $k\in\{2,3\}$, subtracting $Y$ from $k$ fixed noise coordinates with prescribed signs yields a Gaussian vector of mean $-a\mathbf 1$ and covariance $I_k+\mathbf 1\mathbf 1^\top$; all $k$ signed noise scores exceed $Y$ precisely when this vector lies in the positive orthant. Dropping the nonnegative quadratic form in its negative log-density leaves a constant times $\exp(-t_k\sum_{j=1}^k x_j)$, and integrating over the positive orthant followed by a union bound over sets and signs gives
\[
 p U_{k+1,c}\le
 \binom{m}{k}\frac{e^{-ka^2/(2(k+1))}}{\sqrt{k+1}}
 \left(\frac{2}{t_k\sqrt{2\pi}}\right)^k .
\]

For $k\in\{4,5,6\}$, we bound the tail via negative moments of a transformed order statistic. Let $X_{(k)}$ be the $k$th largest noise magnitude; achieving $\mathcal R\ge k+1$ with $Y>0$ requires $Y\le X_{(k)}$, where $X_{(k)}$ is independent of $Y$. Because $u(X_{(k)})$ is the $k$th smallest of $n-1$ independent $\operatorname{Unif}(0,1)$ variables, it follows a $\operatorname{Beta}(k,n-k)$ distribution. Integrating the tangent bound $\varphi(z)\le e^{-vz+v^2/2}/\sqrt{2\pi}$ ($v>0$) over $z\ge x$ gives $Q(x)\le e^{-vx+v^2/2}/(v\sqrt{2\pi})$. Applying this bound inside $Q(a-X_{(k)})u(X_{(k)})^\ell$ with parameters $v=\ell t_\ell$ and $v=t_\ell$ for the two tails cancels the exponential factors in $X_{(k)}$, yielding for every integer $0<\ell<k$
\begin{align*}
 p U_{k+1,c}&\le \E Q(a-X_{(k)})\\
 &\le \frac{e^{-\ell a^2/(2(\ell+1))}}{\ell t_\ell\sqrt{2\pi}}
 \left(\frac{2}{t_\ell\sqrt{2\pi}}\right)^\ell
 \prod_{j=1}^\ell\frac{n-j}{k-j},
\end{align*}
where the final product is $\E[u(X_{(k)})^{-\ell}]$. We evaluate this bound at $\ell=3$ for $k=4$ and at $\ell=4$ for $k=5,6$.

To ensure that a single table succeeds for all $c\ge 20$, divide the bounds above by $L(a)^\eta$ to obtain upper bounds $\widehat U_r(a)\ge U_{r,c}$, and replace $Q(a)/p$ by $U(a)/L(a)^\eta$ in $T_c$. For each fixed table, the resulting upper bound $\widehat T(a)$ is a nonnegative linear combination of functions of the form
\[
 \frac{a^{-j}e^{-\rho a^2/2}}{L(a)^\eta}
 =(2\pi)^{\eta/2}a^{\eta-j}(1+a^{-2})^\eta
 e^{-(\rho-\eta)a^2/2},
\]
each strictly decreasing in $a$ because $j\ge 1$ and $\rho\ge 2/3>\eta$. Since the coefficients do not depend on $a$, it suffices to evaluate $\widehat T(a)$ at $a_{20}$. In expectation, the multipliers are bounded by $A_r b_r$ for $r\le 6$ and $1$ for $r=7$; rounding upward gives
\[
\begin{array}{c|rr}
 r&\widehat U_r(a_{20})&\text{Multiplier}\\ \hline
3&2.57\cdot 10^7&1.110\cdot 10^{-8}\\
4&179&2.252\cdot 10^{-4}\\
5&8.10&0.01944\\
6&0.630&0.16619\\
7&0.126&1
\end{array}
\]
Adding the missing-pair bound yields $\E[\one_E+\widehat T(a_{20})]<0.715$. Consequently, there exists a fixed table avoiding $E$ and satisfying $\widehat T(a_{20})<1$; since the longest-prefix rule does not depend on $a$, this single table meets the worst-state error target for every $c\ge 20$.\hfill$\square$

\section*{Acknowledgment}
The authors used OpenAI's ChatGPT to assist with language editing in the manuscript and supplementary material, exploring intermediate algebraic steps and proof organization in Sections~II--VII and Appendices~A--C, and developing numerical and plotting scripts. All mathematical statements, complete proofs, and numerical results were thoroughly reviewed and independently verified by the authors, who take full responsibility for the accuracy and integrity of the work.

\pdfbookmark[1]{References}{mainrefs}

\clearpage
\pdfbookmark[0]{Supplementary Material}{supplement}
\setcounter{section}{0}
\setcounter{equation}{0}
\setcounter{table}{0}
\setcounter{figure}{0}
\renewcommand{\thesection}{\Roman{section}}
\renewcommand{\theHsection}{supp.\arabic{section}}
\renewcommand{\theHsubsection}{supp.\arabic{section}.\arabic{subsection}}
\renewcommand{\theHequation}{supp.\arabic{equation}}
\renewcommand{\theHtable}{supp.\arabic{table}}
\renewcommand{\theHfigure}{supp.\arabic{figure}}
\renewcommand{\theequation}{S\arabic{equation}}
\renewcommand{\thefigure}{S\arabic{figure}}
\renewcommand{\thetable}{S\Roman{table}}

\begin{center}
{\LARGE Supplementary Material for\\The Storage Cost of a Delayed Index in Gaussian Sign Detection\par}
\medskip
{\large Wei~Su and Xueqiao~Wang\par}
\end{center}

\section{Waveform dataset and score construction}
This supplement provides full details for the seismic polarity experiment summarized in Section~\mbox{VII-C} of the main paper. Even among traces whose polarity is correctly determined when the arrival time is known, the true arrival may rank first in magnitude on one trace yet fall behind several competing times on another. To quantify how well empirical rank and error statistics on past traces forecast the storage needed on future traces, we compare two analytical predictions for the binary affine code of Section~\mbox{VII-C} under design-averaged class-balanced error (whereas Theorem~1 of the main paper characterizes the optimal code under worst-state risk).

We use the first $200{,}000$ traces of the Southern California Seismic Network first-motion polarity test set \cite{sup-ross,sup-sc}. Rows $1$--$40{,}000$ form the development block, while rows $40{,}001$--$100{,}000$ and $100{,}001$--$200{,}000$ form Evaluation Blocks~1 and~2, respectively. To prevent event leakage across splits, we remove every trace belonging to an earthquake event that appeared in any earlier block before discarding traces with unknown polarity (label~2). The resulting sample sizes are summarized in Table~\ref{tab:data}.

\begin{table}[!ht]
\centering
\caption{Traces with known polarity after excluding earlier events.}\label{tab:data}
\begin{tabular}{@{}lrr@{}}\toprule
Block & Traces & Distinct events\\\midrule
Development & 14,713 & 13,070\\
Evaluation 1 & 14,099 & 12,244\\
Evaluation 2 & 13,710 & 11,499\\\bottomrule
\end{tabular}
\end{table}

In the archived traces, the reference arrival always lies at sample index $300$ (zero-indexed). To conceal this location from the encoder, we draw $I$ uniformly from $\{0,\ldots,63\}$ independently of the trace and extract a $296$-sample window $X_0,\ldots,X_{295}$ beginning at sample $264-4I$. The $n=64$ candidate arrival times are $t_j=36+4j$ for $j=0,\ldots,63$, placing the true arrival at $t_I$. The encoder observes only the extracted waveform window, the decoder learns $I$ after compression, and performance is scored against the recorded ground-truth polarity.

At each candidate time $t=t_j$, we compare the short-term post-arrival mean amplitude against the preceding baseline using the normalized score
\begin{equation}
 S_j=\frac{\langle X\rangle_{t+2:t+4}-\langle X\rangle_{t-20:t-1}}
 {\sqrt{\langle X^2\rangle_{t-34:t-3}+10^{-6}}},
\end{equation}
where $\langle X\rangle_{l:r}$ denotes the sample mean from index $l$ through $r$ inclusive. The sign of $S_j$ provides the uncompressed polarity estimate (label~$1$ for $S_j<0$ and $0$ otherwise), and the encoder orders the $64$ candidate times by decreasing $|S_j|$, breaking ties in favor of earlier times. All archived waveforms are processed without adding synthetic noise.

\section{Rank-retention recursion and budget predictions}
\subsection{Retention probabilities under random affine codes}
Recall from Section~\mbox{VII-C} of the main paper that for $1\le B\le n$, we draw $A$ uniformly from all invertible $n\times n$ binary matrices over $\mathbb F_2$ whose first column is all ones, draw $v\in\mathbb F_2^n$ independently and uniformly, and fix both across traces. Letting $A_B$ denote the first $B$ columns of $A$, each message $M\in\mathbb F_2^B$ produces the decoded bit vector $A_B M\oplus v\pmod 2$. Scanning the rows of $A_B$ in decreasing order of $|S_j|$, the encoder retains each row that increases the binary rank over $\mathbb F_2$ and solves the resulting $B$ independent equations for $M$ to reproduce those $B$ signs \cite{sup-fos}.

Let $P_k(B)$ denote the probability over random designs $(A,v)$ that the $k$th row in score order is retained. Because every row of $A_B$ starts with $1$ and is therefore nonzero, the first row is always retained ($P_1(B)=1$). Conditional on the first $k-1$ rows of $A_B$ having rank $l$ ($1\le l\le B$), the probability of retaining the $k$th row ($2\le k\le n$) is
\begin{equation}\label{eq:pivotS}
 q_{kl}=\frac{1-2^{l-B}}{1-2^{k-1-n}}.
\end{equation}
To verify \eqref{eq:pivotS}, note that every linearly independent prefix of $k-1$ full rows starting with $1$ admits the same number of invertible completions. Among the $2^{n-1}$ vectors in $\mathbb F_2^n$ with first coordinate $1$, exactly $2^{k-2}$ lie in the span of the first $k-1$ full rows (those formed by odd-weight linear combinations), leaving an excluded fraction of $2^{k-2}/2^{n-1}=2^{k-1-n}$. Likewise, because the first $k-1$ rows of $A_B$ have rank $l$ and all begin with $1$, exactly $2^{l-1}$ of the $2^{B-1}$ vectors in $\mathbb F_2^B$ starting with $1$ lie in their span; thus a fraction $2^{l-B}$ of full rows starting with $1$ fail to increase the rank of $A_B$ (a superset of the $2^{k-1-n}$ excluded full rows), yielding \eqref{eq:pivotS}.

Equation~\eqref{eq:pivotS} defines a Markov recursion for the rank distribution across steps $k=1,\ldots,n$: starting from rank $1$ at $k=1$, the rank advances from $l$ to $l+1$ at step $k$ with probability $q_{kl}$ and remains at $l$ otherwise. Averaging $q_{kl}$ against the rank distribution after $k-1$ steps yields $P_k(B)$, which automatically satisfies $\sum_{k=1}^n P_k(B)=B$ because every invertible $A$ yields exactly $B$ pivot rows.

Let $r\in\{1,\ldots,n\}$ be the rank of the reference arrival $t_I$ in score order and $E_0\in\{0,1\}$ its uncompressed polarity error indicator. Retaining row $r$ preserves its uncompressed outcome $E_0$ (whether correct or erroneous), whereas skipping row $r$ leaves its offset bit in $v$ unused, making the decoded decision an independent fair coin flip conditional on $A$ and the scores. Averaging over random designs with equal weights on the two polarity classes therefore yields the expected class-balanced error
\begin{equation}\label{eq:prediction}
 e(B)=\tfrac12+\E\bigl[(E_0-\tfrac12)P_r(B)\bigr],
\end{equation}
which depends on the waveform distribution solely through the joint distribution of $(r,E_0)$.

\subsection{Two predictions from the development block}
On the development block, the uncompressed class-balanced error is $e_0\simeq 3.802\%$ (unrounded value $0.03801861139$). From this block alone, we form two predictions of $e(B)$:
\begin{itemize}
 \item \emph{Orthogonal Gaussian model:} Fit the amplitude $a=Q^{-1}(e_0)$ to match $e_0$, where $Q$ is the standard normal upper tail. With $Y\sim\mathcal N(a,1)$ representing the signed Gaussian score at the true location, conditional on $Y=y$ we have $E_0=\mathbf 1_{\{y<0\}}$ and $r-1\sim\operatorname{Bin}(n-1,2Q(|y|))$, which we substitute into \eqref{eq:prediction}.
 \item \emph{Empirical rank-and-error model:} Substitute the empirical joint distribution of $(r,E_0)$ measured on the development block directly into \eqref{eq:prediction}.
\end{itemize}

On both evaluation blocks, we evaluate the same $24$ independent random affine designs at every bit budget $B\in\{1,\ldots,64\}$, storing one $B$-bit message per trace for each design. For each target exponent $\eta\in\{0.65,0.80,0.90\}$, we average the class-balanced error over the $24$ designs at each $B$ and record the smallest budget achieving error at most $e_0^\eta$ (computed using the unrounded development error $e_0$).

\section{Results for 64 candidate times}

\begin{table}[!ht]
\centering
\caption{Smallest bit budget achieving the stated balanced error target.}\label{tab:targets}
\begin{tabular}{@{}crrrrr@{}}\toprule
$\eta$ & Target & Gaussian & Rank and error & Block 1 & Block 2\\\midrule
$0.65$ & $11.940\%$ & 20 & 4 & 5 & 5\\
$0.80$ & $7.311\%$ & 32 & 7 & 8 & 8\\
$0.90$ & $5.272\%$ & 43 & 12 & 17 & 30\\\bottomrule
\end{tabular}
\end{table}

Although both predictions match $e_0$ at full storage ($B=64$), their bit-budget forecasts diverge sharply (Table~\ref{tab:targets}). At $\eta=0.80$, the orthogonal Gaussian model predicts $32$ bits, whereas using the empirical $(r,E_0)$ distribution predicts $7$ bits---just one bit below the $8$ bits required on both evaluation blocks. A similar one-bit gap appears at $\eta=0.65$, where the rank-and-error prediction of $4$ bits closely tracks the $5$ bits needed on both blocks, compared with $20$ bits under the Gaussian fit.

\begin{figure}[!ht]
\centering
\includegraphics[width=.82\linewidth]{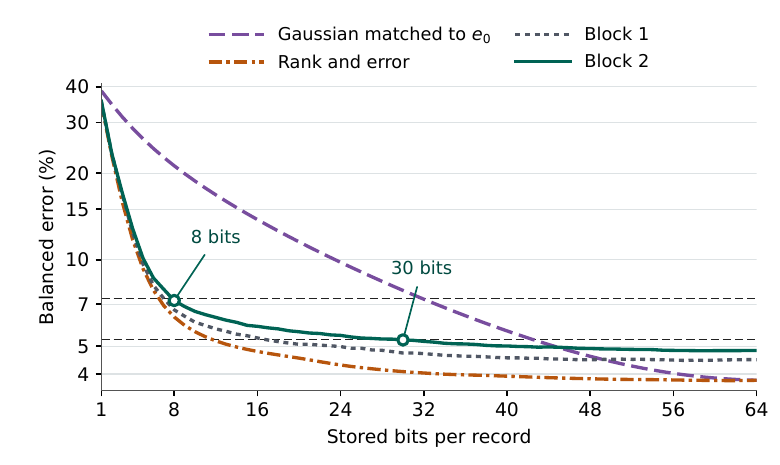}
\caption{Class-balanced error with $64$ candidate times on a logarithmic vertical scale. Each evaluation curve averages $24$ random affine designs at every bit budget; circles mark the first crossings on Block~2 at $8$ bits ($\eta=0.80$) and $30$ bits ($\eta=0.90$).}\label{fig:wave}
\end{figure}

At the stricter target $\eta=0.90$ ($5.272\%$), the development ranks and errors forecast $12$ bits, whereas Evaluation Blocks~1 and~2 require $17$ and $30$ bits, respectively. On Block~2, the target lies only $0.445$ percentage points above the uncompressed balanced error of $4.827\%$. Because the measured error need not decrease monotonically with the bit budget, we report the first crossing of each target. As shown in Fig.~\ref{fig:wave}, the Block~2 error curve is nearly flat where it crosses the $5.27226\%$ target, dropping from $5.28658\%$ at $29$ bits to $5.25505\%$ at $30$ bits. Shifting the target upward by just $0.05$ percentage points lowers the required budget to $27$ bits, while shifting it downward by the same amount raises it to $32$ bits, illustrating how small discrepancies near the target can translate into multi-bit swings in the required storage budget.

\pdfbookmark[1]{References}{supprefs}
\end{document}